\documentclass[lettersize,journal]{IEEEtran}
\usepackage{amsmath,amsfonts}
\usepackage{array}
\usepackage[caption=false,font=normalsize,labelfont=sf,textfont=sf]{subfig}
\usepackage{textcomp}
\usepackage{stfloats}
\usepackage{url}
\usepackage{verbatim}
\usepackage{graphicx}
\graphicspath{{figures/}}
\usepackage{cite}
\usepackage{soul}
\usepackage{tcolorbox}
\usepackage{CJKutf8}
\usepackage{multirow}
\usepackage{xcolor}
\usepackage{threeparttable}
\usepackage{comment}
\usepackage{hyphenat}
\usepackage{microtype}
\usepackage{booktabs}
\usepackage{colortbl}
\usepackage[hidelinks]{hyperref}
\definecolor{best}{HTML}{F6B26B}
\definecolor{second}{HTML}{FCE5CD}
\definecolor{grey}{HTML}{D1D3D4}

\usepackage[ruled,linesnumbered]{algorithm2e}

\newcommand{\tightcolorbox}[2]{%
	{\setlength{\fboxsep}{1pt}\colorbox{#1}{#2}}%
}

\definecolor{headergray}{gray}{0.90}
\definecolor{rowgray}{gray}{0.95}

\makeatletter
\AddToHook{cmd/maketitle/before}{%
  \markboth{}{}%
  \g@addto@macro\@author{\thanks{This work has been submitted to the IEEE for possible publication.}}%
}
\makeatother
\AddToHook{cmd/maketitle/after}{%
  \begingroup\footnotesize\enlargethispage{\baselineskip}\endgroup
}
\begin{document}

\title{From Self-Assessment to Reference Guidance:\\
Test Input Prioritization for DNNs\\
with Foundation Models}

\author{Haoran~Li,
		Entong~Liu,
        Shihai~Wang,
		Jialuo~Chen,
		Guiren~Zhan,
		Wenjing~Zhu,
		Jiahou~Li,
		and Lunjie~Gao
\thanks{Haoran Li, Shihai Wang, Guiren Zhan, Wenjing Zhu, Jiahou Li, and Lunjie Gao are with Beihang University, Beijing, China (e-mail: li\_Haoran@buaa.edu.cn; wangshihai@buaa.edu.cn).}%
\thanks{Entong Liu is with Hong Kong Metropolitan University, Hong Kong, China.}%
\thanks{Jialuo Chen is with Zhejiang University, Hangzhou, China (e-mail: chenjialuo@zju.edu.cn).}%
\thanks{Haoran Li's ORCID is 0009-0000-8290-8167.}%
\thanks{Corresponding author: Shihai Wang.}}

\maketitle

\begin{abstract}
Modern AI-enabled software increasingly relies on predictions produced by deep neural networks (DNNs).
However, misclassifications remain difficult to eliminate and can compromise reliability in practical deployment.
Systematic DNN testing is therefore essential.
With limited labeling budgets, test input prioritization directs testing effort toward unlabeled inputs that are more likely to induce failures.
However, existing methods typically derive self-assessment signals only from the model under test (DUT).
Exclusive reliance on the DUT makes self-assessment signals dependent on its learned representation patterns.
The representational capacity of a single model may be insufficient for all discriminative requirements of the target task, resulting in blind spots in self-assessment.
Such blind spots typically lead to underestimation of the uncertainty of inputs likely to induce failures, thereby lowering their testing priority.

To address these limitations, we propose \textsc{ReMaP} (\textbf{Re}ference \textbf{M}odel \textbf{a}udited \textbf{P}rioritization), which introduces information from a pretrained foundation model (FM) to complement DUT self-assessment.
To adapt FM feature representations to the class distinctions required by the target classification task, \textsc{ReMaP} adjusts the feature geometry at global and within-class levels.
The uncertainty of each DUT prediction is estimated separately in the self-assessment and adapted reference spaces.
Finally, reference-side uncertainty is integrated with self-assessment uncertainty according to reference classification reliability to yield the final prioritization score.
Across seven datasets spanning three modalities and nominal, corrupted, and adversarial scenarios, \textsc{ReMaP} achieves the highest APFD in 16 of 17 settings, with relative APFD improvements of 7.0\%--54.8\% over the strongest baselines.
Moreover, our proposed method achieves superior test input selection under fixed labeling budgets.
These results demonstrate that this study offers a new perspective on test input prioritization by reframing it as uncertainty calibration guided by foundation models.
\end{abstract}


\section{Introduction}
\label{sec_intro}

Deep Neural Networks (DNNs) have demonstrated remarkable capabilities in representative intelligent tasks such as face recognition \cite{facenet}, speech recognition \cite{deepspeech2}, and machine translation \cite{machine_translation}.
They have consequently become integral components of modern AI-enabled software.
Nevertheless, misclassifications remain difficult to eliminate due to factors including data distributions, model architectures, and training procedures \cite{deepxplore,deepgauge}.
When integrated into operational software systems, such errors can manifest as unintended system-level behaviors and hinder reliable deployment in safety-critical settings \cite{deepxplore,deepgauge}.
Accordingly, systematic testing of DNN-driven software and early identification of potential failures are essential to ensuring software reliability \cite{ml_testing_survey}.

Comprehensive DNN testing requires a large collection of previously unseen test inputs.
In practice, test inputs are collected from operational environments or generated using testing techniques \cite{deepxplore,deepgauge}.
However, these candidates are typically unlabeled, so the correctness of DNN predictions can be verified only after manual annotation.
Under a limited labeling budget, only a subset of the inputs can be manually labeled.
In this setting, test input prioritization (TIP) has been adopted to prioritize candidate inputs that are likely to induce model failures \cite{wong1997study,apfd}.
It estimates each candidate's likelihood of inducing a misclassification from available information and prioritizes the candidates accordingly.
This process directs limited labeling resources toward inputs that are more likely to be misclassified, enabling earlier exposure of potential failures.

In recent years, test input prioritization methods have progressively expanded the range of information they exploit from the DNN under test (DUT) and its associated data.
Coverage methods \cite{deepxplore,deepgauge} first use neuron activation states to characterize the extent to which candidate inputs exercise the DUT's internal behavior.
Surprise Adequacy \cite{sa_icse,simple_tip} further compares the internal representation of each candidate input with the distribution of training representations to quantify its surprise.
MaxP \cite{maxp}, Margin \cite{margin}, and DeepGini \cite{deepgini} instead estimate predictive uncertainty directly from DNN output probabilities.
NNS \cite{nns} and DATIS \cite{datis} further incorporate information from local feature neighborhoods.
Although existing prioritization methods have extended their analyses to DNN output decisions and local representation structures, their judgments remain constrained by information derived from the DUT and its associated data.

Moving beyond DUT self-assessment in test input prioritization requires addressing two interrelated challenges: identifying an independent reference and incorporating it effectively.
\textbf{(1) Signals derived from the DUT may inherit blind spots from representation patterns associated with misclassifications.}
Existing prioritization methods typically construct prioritization signals from information provided by the DUT and its internal representations.
For misclassifications induced by flawed representation patterns, the DUT's representations can remain consistent with the incorrect predictions and preserve the same blind spots.
As a result, the corresponding inputs can receive low uncertainty estimates and may not be prioritized early for testing.
Therefore, incorporating a reference perspective external to the DUT may provide complementary information for prioritization, thereby mitigating these blind spots and improving the calibration of prioritization decisions.
\textbf{(2) Reference information may not align with the target classification task or provide reliable guidance for prioritization.}
Pretrained foundation models (FMs) encode transferable general priors and thus represent a potential source of such external reference information \cite{bommasani2022FoundationModels}.
However, their general pretraining objectives do not naturally align with the class distinctions required by the target classification task, and reference signals derived directly from their feature spaces may not capture task-specific discriminative information.
Moreover, FMs may differ in their ability to distinguish the target classes, and their reference signals therefore need not be equally reliable.
Therefore, directly incorporating such information into prioritization may lead to inaccurate uncertainty estimates, thereby producing unreliable priority assignments.

In this paper, we propose \textsc{ReMaP} (\textbf{Re}ference \textbf{M}odel \textbf{a}udited \textbf{P}rioritization), a test input prioritization approach that introduces a pretrained FM as a reference model (RM) to provide complementary information for DUT self-assessment.
To align RM reference signals with the class distinctions required by the target task, \textsc{ReMaP} adapts the RM feature geometry both globally and within each class.
Specifically, it shapes the global RM geometry toward the task structure captured by the DUT and reweights directions associated with within-class variation to better adapt the RM feature space to the target classification task.
Each test input is subsequently evaluated in both the DUT representation space and the adapted RM representation space, yielding two uncertainty estimates.
The estimate derived from the DUT space quantifies the uncertainty of the DUT's self-assessment, whereas that derived from the RM space provides a complementary reference for the same DUT prediction.
To ensure that reference uncertainty is incorporated in accordance with the RM's discriminative capability, \textsc{ReMaP} determines its contribution to DUT self-assessment based on reference-side classification reliability.
The uncertainty resulting from this fusion serves as the final prioritization score for test inputs.

Extensive experiments demonstrate that \textsc{ReMaP} attains the highest APFD in 16 of 17 prioritization settings.
Its relative APFD improvements over the strongest baselines from the four method families range from 7.0\% to 54.8\%.
This conclusion is drawn from a broad evaluation across data modalities, data scenarios, DUT architectures, and baselines.
Specifically, seven datasets from image, point cloud, and audio modalities are evaluated under nominal, corrupted, and adversarial scenarios.
The study considers DUT architectures ranging from the classic LeNet \cite{lenet} to Transformer-based models \cite{deit,ast} and compares \textsc{ReMaP} with 26 baselines.
Furthermore, this advantage extends to test input selection under fixed labeling budgets.
Its overall time cost remains acceptable despite the additional computation required for RM feature extraction.

To summarize, the main contributions of this study are as follows:
\begin{enumerate}
\item We propose \textsc{ReMaP}, a test input prioritization approach that introduces a pretrained foundation model as an independent reference for complementing the information available from the DUT and its associated data.
\item We develop a reliability-guided integration mechanism that adapts the RM feature geometry to the target task and fuses uncertainty estimates from the DUT and RM representation spaces for test input prioritization.
\item We conduct a comprehensive evaluation on seven datasets spanning image, point cloud, and audio modalities.
The evaluation covers nominal, corrupted, and adversarial scenarios, six DUT architectures, and 26 baselines.
The results demonstrate that \textsc{ReMaP} achieves superior performance in both test input prioritization and selection.
\item To support future research in the community, the implementation code is publicly available on GitHub \cite{remap_github}.
\end{enumerate}

\section{Preliminary}
\label{sec_pre}

\subsection{Deep Neural Network}

A DNN model can be regarded as a mapping $\mathcal{F}:\mathcal{X} \to \mathcal{Y}$ between an input space $\mathcal{X}$ and an output space $\mathcal{Y}$.
The mapping is obtained by stacking multiple layers, whose parameters are optimized on a labeled training set rather than specified manually.
The layers preceding the output transform the input into intermediate representations, which are commonly referred to as features.
This paper focuses on DNN models for classification tasks.
In this setting, the output space is a finite set of $C$ class labels $\mathcal{Y} = \{1, 2, \cdots, C\}$.
For an input $x \in \mathcal{X}$, the model computes a probability vector $\mathbf{p} = \left[ p^1, p^2, \cdots, p^C \right]$ over these classes.
Each entry $p^i$ is the estimated probability of $x$ belonging to class $i$.
The predicted label follows from this vector as $\hat{y} = \arg\max_i \{\mathbf{p}\}$.
An input is misclassified when $\hat{y}$ differs from its ground-truth label $y$.
Such inputs are referred to as fault-inducing inputs and are the ones that DNN testing aims to expose.

\subsection{Test Input Prioritization}

DNN testing is conducted on a candidate set comprising inputs collected from operational environments or generated synthetically.
Because ground-truth labels are unavailable for the candidate inputs, assessing the correctness of the model's predictions requires manual labeling.
However, a limited labeling budget restricts this assessment to a fraction of the candidate set.
Test input prioritization therefore seeks to rank fault-inducing inputs higher than the remaining candidates \cite{wong1997study,apfd}.
The highest-ranked portion of the resulting sequence is expected to expose more faults than the corresponding portion of an unprioritized sequence at an equivalent labeling cost.

Construction of this ordering requires a label-free estimate of the likelihood that each input is fault-inducing.
The evidence used for such estimates may originate from the candidate inputs, the model under test, or both.
Typical evidence includes the inputs themselves, output probability vectors, and internal feature representations.
The resulting estimate serves as a prioritization score for each candidate.
Candidates with a higher estimated likelihood of being fault-inducing are assigned higher priorities to improve testing efficiency.

\subsection{Foundation Models}

Foundation models (FMs) are general-purpose models pretrained on large-scale datasets and adaptable to a broad range of tasks \cite{bommasani2022FoundationModels}.
This pretraining enables FMs to capture high-level semantic structures and latent relationships from diverse data, equipping them with broad prior knowledge and transferable representations that support strong generalization across tasks.
The pretrained knowledge and representations of FMs can be adapted to various downstream tasks through fine-tuning or feature adaptation.
The DNNs under test in this study are closed-set classifiers trained for a single task over a fixed label space.
In contrast, FMs can leverage their pretrained knowledge to characterize test inputs within a broader semantic space, thereby providing more comprehensive representations for misclassification detection \cite{decider,great_md_alike}.

\subsection{Feature-Space Ambiguity Score}
\label{sec_feature_space_ambiguity}

To characterize the ambiguity of a given predicted class in feature space, we adopt the ambiguity score introduced in \textsc{DuFP} \cite{dufp}.
Built on class-conditional KNN density estimates from the training set, this score compares the posterior probabilities of the predicted class and its strongest competitor.
The score is defined as follows.
Let $z$ denote the feature representation of a given input.
For each class $c\in\mathcal{Y}$, let $\mathcal{Z}_{c}$ denote the set of feature representations of training instances labeled $c$.
Let $n_c=|\mathcal{Z}_c|$ and $N=\sum_{c\in\mathcal{Y}}n_c$ denote the corresponding class size and total training-set size, respectively.
Following \textsc{DuFP} \cite{dufp}, the class-specific neighbor count is set to $k_c=n_c\eta$, where $\eta=\alpha/\sqrt{N/C}$ and $\alpha$ is a global neighborhood-scale parameter.
The KNN class-conditional density of $z$ with respect to class $c$ is estimated as $\hat f(z\mid c)$ based on its $k_c$ nearest neighbors in $\mathcal{Z}_{c}$.
Accordingly, the posterior probability that the input belongs to class $c$ is estimated as
\begin{equation}
\hat{P}(y=c\mid z)=
\frac{\hat{f}(z\mid c)\pi_c}
{\sum_{c'\in\mathcal{Y}}\hat{f}(z\mid c')\pi_{c'}},
\label{eq_pre_posterior}
\end{equation}
where $\pi_c=n_c/N$ denotes the class prior estimated from the training set.

For a given predicted class $\hat y$, the strongest competing class $c^{*}$ is defined as the class other than $\hat y$ with the largest posterior probability.
The ambiguity score is then defined as the ratio between the posterior probabilities of this competing class and the predicted class:
\begin{equation}
s_{\mathrm{amb}}(z;\hat y)=
\frac{\hat P(y=c^{*}\mid z)}
{\hat P(y=\hat y\mid z)}.
\label{eq_pre_ambiguity}
\end{equation}
A higher ambiguity score indicates that the competitor's posterior probability approaches or exceeds that of the predicted class, thereby characterizing a prediction that is more ambiguous and more likely to be misclassified.

\section{Methodology}
\label{sec_method}

\subsection{Motivation}
The design of \textsc{ReMaP} is guided by the following motivations.
\textbf{(1) Transferable knowledge encoded in a foundation model provides a complementary reference for the self-assessment of the DUT.}
Existing prioritization methods typically derive signals from test inputs, the DUT itself, and the predictions and feature representations produced by the DUT.
These signals inevitably reflect the representation patterns learned by the DUT during training.
Misclassifications by the DUT can arise when learned representation patterns do not adequately capture the class distinctions required by the task, and the corresponding self-assessment signals therefore often inherit the same blind spots.
For example, some test inputs from class $A$ are incorrectly embedded by the DUT in a region populated by training samples from class $B$ and are consequently predicted as class $B$.
The local feature relations in that region provide strong support for these predictions, yielding low uncertainty estimates that fail to accurately reflect whether the predictions are correct.
By contrast, FMs are pretrained on broader and more diverse data, enabling them to learn more robust and transferable representation patterns.
Without task-specific fine-tuning, \textsc{ReMaP} incorporates this information into DUT self-assessment as a complementary reference to mitigate blind spots in that self-assessment.
\textbf{(2) The calibration value of reference information depends on its relevance to the classification task and its reliability.}
Although FMs encode transferable knowledge through pretraining, their feature spaces do not naturally align with the class distinctions required by the target classification task.
Effective calibration of DUT self-assessment requires reference representations that reflect the class distinctions required by the target task.
Even when FM representations are semantically relevant to the target task, different FMs can vary in their ability to discriminate classes in the target dataset, and the resulting reference signals may consequently differ in their calibration value.
For example, reference signals from an FM with limited ability to distinguish the target classes should exert less influence on calibration.
By contrast, signals from an FM with stronger class discrimination should exert greater influence.
Accordingly, the contribution of reference information to calibrating DUT self-assessment should be determined jointly by its relevance to the target task and its reliability.

\subsection{Overview}
\begin{figure*}[t]
    \centering
    \includegraphics[width=\textwidth,trim=0.05in 0.05in 0.05in 0.05in,clip]{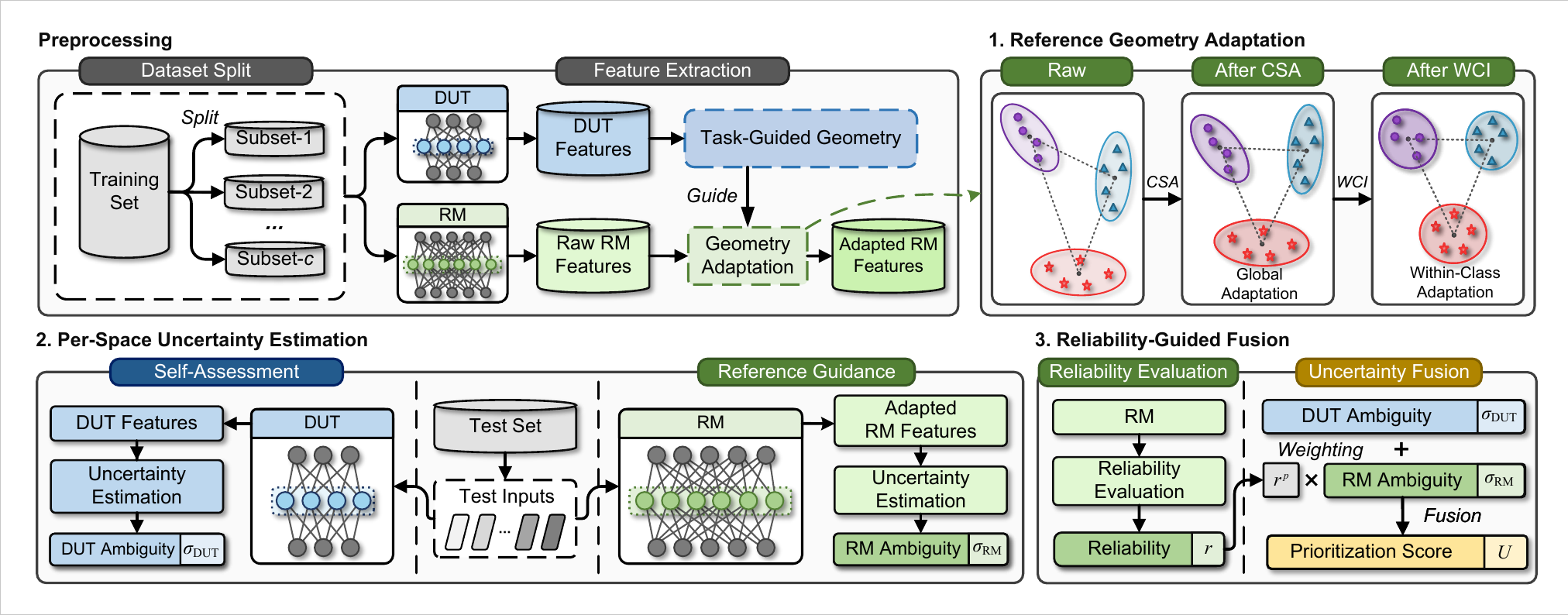}
    \caption{The Workflow of \textsc{ReMaP}.}
    \label{fig:remap_workflow}
\end{figure*}

Building on the above motivations, a pretrained FM is selected as the reference model (RM).
Reference information is then used to calibrate the DUT uncertainty estimate, which is subsequently used to prioritize test inputs.
As illustrated in Figure~\ref{fig:remap_workflow}, the overall workflow of \textsc{ReMaP} comprises three stages.

\textbf{(1) Reference Geometry Adaptation}.
Reference geometry adaptation is performed on the basis of paired DUT and RM representations of training inputs to align the RM feature space with the class distinctions required by the target task.
At the global level, to transfer the class structure captured by DUT representations to the RM feature space, Cross-Space Alignment (CSA) adapts the global geometry of the RM space toward that structure.
At the local level, to reduce the influence of within-class variation on local neighborhoods, Within-Class Isotropization (WCI) reweights directions in the aligned RM space based on within-class covariance.

\textbf{(2) Per-Space Uncertainty Estimation}.
The prediction produced by the DUT for each test input is evaluated separately in the DUT feature space and the adapted RM feature space.
To quantify the uncertainty of this prediction, the ambiguity score introduced in our prior work \textsc{DuFP} \cite{dufp} is computed from the feature neighborhoods of the respective spaces.
The estimate from the DUT space serves as self-assessment, whereas the one from the RM space provides an independent reference for the same prediction.

\textbf{(3) Reliability-Guided Fusion and Prioritization}.
Reference reliability is quantified by classification accuracy on an evaluation subset of the training set using adapted RM representations.
This reliability determines the contribution assigned to RM uncertainty in calibrating the DUT uncertainty estimate.
The two uncertainty estimates are then integrated into a final prioritization score for each test input.

\subsection{Per-Space Uncertainty Estimation}

An FM-based reference signal for test input prioritization is derived from the selected RM.
A common uncertainty measure is then used to evaluate DUT predictions in the two feature spaces.
It therefore adopts the feature-space ambiguity score introduced in \textsc{DuFP} \cite{dufp}, whose effectiveness in identifying potentially misclassified inputs was established previously.
For the DUT, the activation of the penultimate layer is adopted as the feature representation in accordance with prior practice \cite{frosst2019analyzing, trust_score}.
For the RM, the representation produced for each input by the pretrained foundation model is adopted.
Let $z_{\mathrm{DUT}}(x)$ and $z_{\mathrm{RM}}(x)$ denote the corresponding DUT and RM representations after flattening where necessary.
Before density estimation, the RM representations undergo the reference geometry adaptation described in Section~\ref{sec_reference_geometry}.
The adapted RM representations and the DUT representations are $\ell_2$ normalized, yielding $\tilde z_{\mathrm{RM}}(x)$ and $\tilde z_{\mathrm{DUT}}(x)$, respectively.

Within the two feature spaces, labeled training representations are partitioned according to ground truth labels to construct the respective class-conditional KNN posterior estimators.
Let $\mathcal{F}_{\mathrm{DUT}}$ and $\mathcal{F}_{\mathrm{FM}}$ denote the DUT and the pretrained FM used as the RM, respectively.
For a candidate input $x$, let $\hat y(x)$ denote the predicted label of $\mathcal{F}_{\mathrm{DUT}}$.
For $\mathcal{F}\in\{\mathcal{F}_{\mathrm{DUT}},\mathcal{F}_{\mathrm{FM}}\}$, let $\tilde z_{\mathcal{F}}(x)$ denote the corresponding normalized representation.
The uncertainty associated with $\mathcal{F}$ is computed from the ambiguity score (\hyperref[sec_feature_space_ambiguity]{Section~\ref*{sec_feature_space_ambiguity}}) as
\begin{equation}
\sigma_{\mathcal{F}}(x)
=
\log s_{\mathrm{amb}}\bigl(\tilde z_{\mathcal{F}}(x);\hat y(x)\bigr).
\label{eq_per_space_ambiguity}
\end{equation}
To assess the DUT prediction, the RM ambiguity score remains conditioned on $\hat y(x)$, while the strongest competing class is determined from the RM's class-conditional posterior estimates.

For each DUT prediction, ambiguity estimates are computed in both feature spaces.
The estimate from the DUT feature space reflects the DUT's own uncertainty, whereas that from the RM feature space provides an independent assessment of the same prediction.

\subsection{Reference Geometry Adaptation}
\label{sec_reference_geometry}

Although the RM is selected for the same data modality as the DUT, its representation geometry is determined by a general pretraining objective and is not optimized for the class distinctions required by the current task.
Consequently, direct application of class-conditional KNN density estimation to the raw RM space may yield neighborhoods that are insufficiently aligned with the task-specific class structure.
To mitigate this mismatch, \textsc{ReMaP} adapts the RM feature space at complementary global and class-conditional levels before reference signals are estimated.
Specifically, cross-space alignment adapts the global geometry of the RM feature space at the dataset level, whereas within-class isotropization reweights directions that capture variation within each class.
The combined transformations improve the alignment of RM representations with the class structure of the current task.

\subsubsection{Cross-Space Alignment}

Although the overall class structure of the current task is partly encoded in the DUT feature space, the DUT and RM representations generally differ in dimensionality and coordinate structure.
The task-related geometry reflected by the DUT features cannot therefore be directly used to adapt the RM features.
To bridge the two spaces, \textsc{ReMaP} constructs a linear map from the DUT feature space to the RM feature space.
The DUT and RM feature spaces have dimensions $d_{\mathrm{DUT}}$ and $d_{\mathrm{RM}}$, respectively.
For the $N$ training inputs, let $Z_{\mathrm{DUT}}\in\mathbb{R}^{N\times d_{\mathrm{DUT}}}$ and $Z_{\mathrm{RM}}\in\mathbb{R}^{N\times d_{\mathrm{RM}}}$ denote the corresponding centered feature matrices, with one representation per row.
Following the standard formulation of ridge regression \cite{ridge_regression}, \textsc{ReMaP} estimates the map $W\in\mathbb{R}^{d_{\mathrm{DUT}}\times d_{\mathrm{RM}}}$ from these paired feature matrices as 
\begin{equation}
W
=
\arg\min_{W}
\left\|Z_{\mathrm{DUT}}W-Z_{\mathrm{RM}}\right\|_F^2
+
\lambda\left\|W\right\|_F^2.
\label{eq_cross_space_mapping}
\end{equation}
Here, $\lambda=\lambda_0\operatorname{tr}(Z_{\mathrm{DUT}}^{\top}Z_{\mathrm{DUT}})/d_{\mathrm{DUT}}$, where the scale-independent base coefficient $\lambda_0$ is fixed to $10^{-3}$.
Let $\Sigma_{\mathrm{DUT}}$ and $\Sigma_{\mathrm{RM}}$ denote the covariance matrices of the respective representations over the training set.
The learned map transfers the task-related global structure captured by the DUT into the RM feature space, where it is represented by the task-guided covariance matrix $S$:
\begin{equation}
S
=
W^{\top}\Sigma_{\mathrm{DUT}}W.
\label{eq_task_guided_covariance}
\end{equation}
To remove its overall scale while retaining its directional structure, the covariance target $S$ is normalized to have trace $d_{\mathrm{RM}}$, yielding $\widetilde{S}$.
The global geometry of the RM feature space is adapted toward $\widetilde{S}$ through a covariance matching operation based on CORAL \cite{coral}. 
\begin{equation}
M_{\omega}
=
(1-\omega)I
+
\omega\Sigma_{\mathrm{RM}}^{-1/2}\widetilde{S}^{1/2}.
\label{eq_cross_space_alignment}
\end{equation}
To control the extent of geometric adaptation toward $\widetilde{S}$, \textsc{ReMaP} introduces the parameter $\omega\in[0,1]$ into the transformation based on CORAL.
The RM geometry is adapted more strongly toward the task-guided target as $\omega$ increases, while $\omega=0$ leaves the geometry unchanged.
The aligned RM representation of an input $x$ is obtained as
\begin{equation}
z_{\mathrm{RM}}^{(\omega)}(x)
=
z_{\mathrm{RM}}(x)M_{\omega}.
\label{eq_aligned_rm_representation}
\end{equation}
This controlled global adaptation incorporates task-related structure while preserving the representation information provided by the RM as an independent reference.

\subsubsection{Within-Class Isotropization}

Although cross-space alignment makes the RM's overall geometry more compatible with the current task, only a subset of feature directions in the aligned space may encode the patterns required for class discrimination.
The remaining directions may exhibit weak class separability or be irrelevant to the current task, and their within-class dispersion may interfere with the KNN characterization of local neighborhoods.
To reduce such interference, \textsc{ReMaP} reweights the aligned RM space according to within-class covariance.
\textsc{ReMaP} applies a regularized within-class whitening transformation inspired by Relevant Component Analysis (RCA) \cite{rca}. 
The within-class covariance matrix $\Sigma_{\mathrm w}$ is estimated from the aligned RM features of each class to characterize the corresponding within-class variation.
To remove the overall scale of the covariance estimate, $\Sigma_{\mathrm w}$ is trace normalized as
\begin{equation}
\widetilde{\Sigma}_{\mathrm w}
=
d_{\mathrm{RM}}\,\Sigma_{\mathrm w}/\operatorname{tr}(\Sigma_{\mathrm w}).
\label{eq_within_class_trace_normalization}
\end{equation}
The normalized covariance is combined with the identity matrix to define a regularized within-class whitening transformation \cite{ledoit2004well}. 
\begin{equation}
M_{\beta}
=
\left[
(1-\beta)I
+
\beta\widetilde{\Sigma}_{\mathrm w}
\right]^{-1/2},
\label{eq_within_class_isotropization}
\end{equation}
where $I$ denotes the identity matrix and $\beta\in[0,1]$ controls the strength of covariance-informed reweighting.
The identity term regularizes the transformation and preserves the aligned RM geometry when $\beta$ is small.
Estimated from the aligned RM features of the training set, $M_{\beta}$ is applied to the aligned representations of training and candidate inputs.
The resulting representation of an input $x$ is
\begin{equation}
z_{\mathrm{RM}}^{(\omega,\beta)}(x)
=
z_{\mathrm{RM}}^{(\omega)}(x)M_{\beta}.
\end{equation}
The transformed representation is then $\ell_2$ normalized to obtain $\tilde z_{\mathrm{RM}}(x)$ for class-conditional KNN density estimation.

\subsection{Reliability-Guided Fusion and Prioritization}

The reference uncertainty derived from the RM is not incorporated unconditionally.
Instead, a dataset-level reliability estimate determines the contribution assigned to this reference uncertainty in the fusion process.
The resulting score is then used to prioritize candidate inputs.

\subsubsection{Reliability Estimation}

Reference uncertainty from the RM calibrates the prioritization score according to the class discriminability of the features extracted by the RM.
The RM signal should receive a larger fusion weight when its representation space separates the current classes well.
Otherwise, its calibration effect should be attenuated.

To quantify this discriminability, the training set $\mathcal{D}$ is randomly partitioned into a fitting subset $\mathcal{D}_{\mathrm{fit}}$ and an evaluation subset $\mathcal{D}_{\mathrm{eval}}$ with an 8:2 split.
With $\omega$ and $\beta$ fixed, \textsc{ReMaP} fits the CSA and WCI transformations using only $\mathcal{D}_{\mathrm{fit}}$ and applies them sequentially to the original RM representations of both subsets.
A class-conditional KNN posterior estimator is constructed from the RM representations of $\mathcal{D}_{\mathrm{fit}}$.
For each $x_i\in\mathcal{D}_{\mathrm{eval}}$, let $\hat y_{\mathrm{RM}}^{\mathrm{fit}}(x_i)$ denote the class with the highest estimated posterior probability.
The classification accuracy on $\mathcal{D}_{\mathrm{eval}}$ defines the dataset-level reliability $r$:
\begin{equation}
r
=
\frac{1}{|\mathcal{D}_{\mathrm{eval}}|}
\sum_{(x_i,y_i)\in\mathcal{D}_{\mathrm{eval}}}
\mathbb{I}\bigl\{\hat y_{\mathrm{RM}}^{\mathrm{fit}}(x_i)=y_i\bigr\}.
\label{eq_global_reliability}
\end{equation}
A higher value of $r$ indicates stronger class discriminability of the RM features for the current dataset.
The estimate reuses previously extracted RM features and existing training labels, and therefore requires neither additional forward inference nor additional annotation.
To obtain a reference weight that more strongly suppresses RM signals with low or moderate reliability, \textsc{ReMaP} applies the power transformation $\tau=r^p$ with $p>1$.

\subsubsection{Fusion and Prioritization}

The DUT and RM uncertainty estimates are separately z-score normalized over the candidate input set before reliability-guided fusion, yielding $\tilde{\sigma}_{\mathrm{DUT}}(x)$ and $\tilde{\sigma}_{\mathrm{RM}}(x)$, respectively.
They are combined according to
\begin{equation}
U(x)
=
\bigl(1-\tau\bigr)\tilde{\sigma}_{\mathrm{DUT}}(x)
+
\tau\tilde{\sigma}_{\mathrm{RM}}(x).
\label{eq_reliability_guided_fusion}
\end{equation}
The resulting score prioritizes inputs that are more likely to be misclassified.
The candidate inputs are then prioritized according to their fused uncertainty to form the final test input sequence.

\section{Experimental Design}
\label{sec_experiment}
To provide a comprehensive evaluation of \textsc{ReMaP}, experiments were conducted across a range of experimental configurations.
The following subsections detail the experimental settings.
\subsection{Datasets and Models}

The evaluation covers five image datasets, one point cloud dataset, and one audio dataset.
The image datasets span a wide range of input complexity.
At the simple end lie MNIST \cite{mnist} and Fashion-MNIST \cite{fashionmnist}, each providing 10,000 test images alongside a training pool of 60,000, all in grayscale at a resolution of $28 \times 28$.
Their ten labels denote the handwritten digits from 0 to 9 in the former case and ten clothing categories in the latter.
In the middle of this range, CIFAR-10 \cite{cifar10} moves to $32 \times 32$ RGB images and covers ten categories of vehicles and animals.
SVHN \cite{svhn} keeps that image format and again uses the ten digits as labels, but draws its 26,032 test images and 73,257 training images from real-world street view house numbers.
At the demanding end, ImageNet-100 \cite{imagenet100_kaggle} was included to examine how the proposed method behaves on multi-class tasks of higher complexity.
This lightweight subset keeps 100 classes from the original ImageNet benchmark \cite{imagenet} without downscaling the images, which lowers the cost of evaluation while retaining a realistic label space.
Such properties have made it a common choice in research on the robustness and safety of DNNs \cite{smir, laidlaw2020perceptual, jain_2024_cvpr}.

For these image datasets, the models under test cover both convolutional and attention-based designs.
LeNet-5 \cite{lenet}, ResNet-20 \cite{resnet}, and VGG-16 \cite{vgg} handle the four low-resolution datasets, and all three were taken from the repositories released by earlier prioritization studies \cite{ats, rts, nss}.
On ImageNet-100, DeiT \cite{deit} serves as the Vision Transformer counterpart and was instantiated from a public checkpoint \cite{deit_hf}.
Because that checkpoint had been trained over the full ImageNet label set, its classifier head was pruned to the 100 classes retained by the subset.

To evaluate the generalizability of \textsc{ReMaP} beyond the image modality, one point cloud dataset and one audio dataset were additionally adopted.
ModelNet40 \cite{modelnet40} is a point cloud dataset constructed from CAD models represented as triangular meshes.
It provides 9,843 training samples and 2,468 test samples across 40 object categories such as airplane, chair, and plant, with 1,024 points sampled from each shape.
It has become a standard benchmark for point cloud classification and is widely adopted to evaluate 3D shape recognition models.
For this dataset, DGCNN \cite{dgcnn} was adopted with a publicly available pretrained checkpoint \cite{dgcnn_pytorch}.
ESC-50 \cite{esc50} is an audio benchmark composed of 2,000 labeled environmental recordings.
It contains 40 clips of five seconds for each of 50 classes, which are loosely grouped into five major categories such as animal sounds, natural soundscapes, and urban noises.
It is one of the most widely used benchmarks for environmental sound classification.
For this dataset, AST \cite{ast} was adopted as the representative audio Transformer model, with a publicly available fine-tuned checkpoint \cite{ast_esc50_hf}.
Following the data partition used to train this checkpoint, the corresponding test split was adopted as the candidate set.

All models were used as released to keep the comparison unaffected by retraining.
Table \ref{tab_models} summarizes the resulting configurations.

\begin{table}[ht]
	\centering
	\caption{Datasets and Models Used in Our Evaluation}
	\label{tab_models}
	\resizebox{\columnwidth}{!}{ 
		\begin{tabular}{cccccccccccccccc}
			\toprule
			\textbf{Dataset Type} & \textbf{Dataset} & \textbf{\#Classes} & \textbf{Candidate Size} & \textbf{Model} & \textbf{Test Accuracy} \\
			\midrule
			
			\multirow{7}{*}{\centering {Image}}
			
			& \multirow{1}{*}{\centering {MNIST \cite{mnist}}} & \multirow{1}{*}{\centering {10}} 
			& 10,000 & LeNet5 \cite{lenet} & 99.03\% \\
			\cmidrule(r){2-6}

			& \multirow{1}{*}{\centering {Fashion-MNIST \cite{fashionmnist}}} & \multirow{1}{*}{\centering {10}} 
			& 10,000 & ResNet20 \cite{resnet} & 92.47\% \\
			\cmidrule(r){2-6}
			
			& \multirow{1}{*}{\centering {CIFAR-10 \cite{cifar10}}} & \multirow{1}{*}{\centering {10}} 
			& 10,000 & ResNet20 \cite{resnet} & 80.30\% \\
			\cmidrule(r){2-6}
			
			& \multirow{1}{*}{\centering {SVHN \cite{svhn}}} & \multirow{1}{*}{\centering {10}} 
			& 26,032 & VGG16 \cite{vgg} & 95.37\% \\
			\cmidrule(r){2-6}

			& \multirow{1}{*}{\centering {ImageNet-100 \cite{imagenet100_kaggle}}} & \multirow{1}{*}{\centering {100}} 
			& 5,000 & DeiT \cite{deit} & 88.78\% \\
			
			\midrule
			
			\multirow{1}{*}{\centering {Point Cloud}}
			
			& \multirow{1}{*}{\centering {ModelNet40 \cite{modelnet40}}} & \multirow{1}{*}{\centering {40}} 
			& 2,468 & DGCNN \cite{dgcnn} & 93.27\% \\

			\midrule

			\multirow{1}{*}{\centering {Audio}}
			
			& \multirow{1}{*}{\centering {ESC\mbox{-}50 \cite{esc50}}} & \multirow{1}{*}{\centering {50}}
			& 400 & AST \cite{ast} & 94.25\% \\
			
			\bottomrule
		\end{tabular}
	} 
\end{table}

\subsection{Reference Models}

To provide reference signals for calibrating the DUT's predictive uncertainty, \textsc{ReMaP} employs a pretrained foundation model as the RM for each modality.
These models are pretrained on large-scale data and provide general representations that are transferable across target datasets.
Moreover, each selected RM differs from its corresponding DUT in model architecture, training data, and training procedure.
For the five image datasets, CLIP ViT-L/14 \cite{clip} serves as the shared RM because of the strong transferability of its visual representations.
Uni3D-B \cite{uni3d} is selected for the point cloud modality to provide transferable 3D representations.
The audio modality uses CLAP \cite{clap} for its ability to represent diverse acoustic semantics.
All RMs are used with their released pretrained weights and are not further trained on the evaluated datasets.

\subsection{Candidate Set Construction}

The inputs encountered after deployment may range from in-distribution samples to ones that drift far from the training distribution, and a robust prioritization method should expose faults across this entire range.
The candidate sets are therefore constructed under three conditions.
The nominal condition consists of in-distribution data and applies to every dataset.
The corrupted and adversarial conditions instead move the candidate set outside the training distribution, the former through the natural shift caused by environmental factors and the latter through the malicious shift induced by deliberate attacks.
For image classification, both shifted conditions rely on widely adopted benchmarks and attack toolkits that keep the resulting sets comparable across studies.
Such protocols are far less established for the point cloud and audio modalities, so ModelNet40 and ESC-50 are evaluated under the nominal condition alone.

The nominal condition needs no construction, since each dataset's original test set is already in-distribution and is used directly as the nominal candidate set \cite{datis, tdpr, certpri, simple_tip}.
For the corrupted condition, MNIST-C and Fashion-C are reused from the public releases of \cite{datis} and \cite{simple_tip}.
The remaining CIFAR-10-C, ImageNet-100-C, and SVHN-C are generated with the common-corruption operators of \cite{imagenet_c}, which span noise, blur, weather, and digital distortions.
Following \cite{nns, prima}, adversarial inputs come from five standard attacks, FGSM \cite{fgsm}, BIM \cite{bim}, PGD \cite{pgd}, CW \cite{cw}, and DeepFool \cite{deepfool}.
Each test input is perturbed by one of them, chosen with equal probability and produced with the torchattacks library \cite{torchattacks}.
Rather than attacking every input, each adversarial candidate set mixes natural and attacked inputs in equal proportion \cite{certpri, prima}.

\subsection{Baselines}

The comparison covers 26 existing techniques, presented below in four families that differ in the signal each draws from the model under test.

\textbf{Coverage-based Methods}. 
Structural coverage was the first signal explored for the prioritization task and remains a common reference point.
Two such criteria were adopted: NAC \cite{deepxplore}, the earliest of them, and KMNC \cite{deepgauge}, a finer-grained refinement of it.
Each was combined with the two standard prioritization strategies \cite{deepgini}: CTM ranks every input by the coverage it attains alone, whereas CAM proceeds greedily, each time taking the input that adds the most previously unreached coverage.
The four resulting configurations took their hyperparameter values from earlier studies \cite{nss, deepgauge}.

\textbf{Surprise-based Methods}. 
Surprise adequacy instead constructs a surprise score from the internal representations an input elicits.
The six adopted metrics are the standard LSA \cite{sa_tosem} and five per-class refinements PC-LSA, PC-DSA, PC-MLSA, PC-MDSA, and PC-MMDSA \cite{simple_tip}.
Each surprise value was then converted into a coverage measure and prioritized under CAM, as prescribed in \cite{simple_tip}.

\textbf{Uncertainty-based Methods}. 
The adopted techniques obtain an uncertainty score in three different ways.
MaxP \cite{maxp}, Margin \cite{margin}, Entropy \cite{deepgini}, and DeepGini \cite{deepgini} are classical scores taken directly from the output probability vector.
LOF \cite{lof} instead considers the density of an input's local neighborhood.
FAST \cite{fast} and NNS \cite{nns} recalibrate the uncertainty scores before the candidates are ranked.

\textbf{Failure mechanism-based Methods}. 
Methods in this family reason about the mechanisms behind a failure rather than about a single score.
CertPri \cite{certpri}, ATS \cite{ats}, RTS \cite{rts}, NSS \cite{nss}, and PRIMA \cite{prima} examine these mechanisms from different perspectives.
Our prior method \textsc{DuFP} \cite{dufp} is included as a baseline within this family.
It constructs dual-perspective uncertainty by combining decision ambiguity with distributional atypicality for prioritization.
MCP \cite{mcp}, DATIS \cite{datis}, and SETS \cite{sets} are formulated as selection rather than prioritization, and each returns a subset of the candidate set under a given labeling budget instead of a complete ordering.
They are therefore evaluated only in RQ2, which is devoted to selection performance.
DATIS differs from the other two in that its two-stage workflow ranks the candidates before eliminating redundancy, so removing the second stage yields a variant capable of producing a complete ordering.
This variant is denoted DATIS$_{\text{r}}$ and is evaluated in RQ1.

Two further techniques were considered but fall outside the present setting.
TDPR \cite{tdpr} is a training-based method that requires access to training-time information, whereas test prioritization is normally performed post hoc on a fixed and fully trained model.
It is therefore incompatible with the trained models adopted in this study.
CES \cite{ces} likewise follows a different paradigm, since it uses representative sampling to estimate the overall accuracy of a model rather than to expose faults early.
The 26 adopted baselines nevertheless cover all four families and include the most recent techniques applicable to this setting.
Unless stated otherwise, each baseline was configured with the hyperparameter values reported in the corresponding publication.

\subsection{Evaluation Metrics}
\label{sec_experiment_metrics}

Two widely used metrics were adopted for evaluation.

\textbf{Average Percentage of Fault Detection (APFD)} \cite{apfd} measures how early the fault-inducing inputs appear in a prioritized test sequence. 
Its value on the entire sequence is given by \eqref{eq_apfd}. 
\begin{equation}\label{eq_apfd}
	APFD = 1 - \frac{TF_1 + TF_2 + \cdots + TF_M}{NM} + \frac{1}{2N}
\end{equation}
where $N$ is the size of the candidate set, 
$M$ is the number of fault-inducing inputs it contains, 
and $TF_i$ is the rank of the $i$-th such input in the sequence. 
APFD ranges from 0 to 1 and a higher value indicates that faults are exposed earlier.
APFD values are reported on a 0--100 scale, with differences expressed in percentage points.

\textbf{Test-Relative Coverage (TRC)} \cite{testrank} instead evaluates the subset that a technique retains under a fixed labeling budget.
Its value on a selected subset $D_S$ is given by \eqref{eq_trc}.
\begin{equation}\label{eq_trc}
	TRC = \frac{|F_S|}{\min(|D_S|, |F|)}
\end{equation}
where $|F_S|$ is the number of fault-inducing inputs in $D_S$, and $|F|$ is the number of such inputs in the whole candidate set.
The denominator is the largest number of faults that a subset of this size could contain, which makes TRC a relative measure.
TRC likewise ranges from 0 to 1 and reaches its maximum when no better subset exists at the same budget.

\subsection{Research Questions}

The evaluation addresses the following four research questions.

\textbf{RQ1. Prioritization}: How effectively does \textsc{ReMaP} assign high ranks to fault-inducing inputs?

\textbf{RQ2. Selection}: How effectively does \textsc{ReMaP} detect fault-inducing inputs under a fixed labeling budget?

\textbf{RQ3. Efficiency}: What time cost does \textsc{ReMaP} incur in prioritizing a candidate set?

\textbf{RQ4. Ablation Study}: How much of the effectiveness of \textsc{ReMaP} is attributable to each of its components?

\subsection{Implementation}

The experimental platform was a workstation running Ubuntu 20.04, with an Intel Xeon Platinum 8352V CPU, an NVIDIA RTX 4090 GPU, and 90\,GB of memory.
The software environment was based on Python 3.8 and PyTorch 1.12.0.
Each experimental configuration was executed five times to reduce the influence of randomness.

\subsection{Hyperparameter Configuration}

The hyperparameters of \textsc{ReMaP} are divided into fixed values and adaptive settings.
The reliability exponent $p$ and the neighborhood scale parameter $\alpha$ in the KNN density estimator were assigned fixed values.
Specifically, $p$ was set to 4 to more strongly suppress the contribution of an RM with low or moderate reliability.
This choice keeps the reliability transformation consistent across configurations and avoids configuration-specific tuning.
The sensitivity of \textsc{ReMaP} to this choice is evaluated in RQ4.
Additionally, the neighborhood-scale parameter $\alpha$ of the KNN density estimator was set to 0.3 following the default setting in \textsc{DuFP} \cite{dufp}.

Specifically, the adaptive settings $\omega$ and $\beta$ are selected sequentially for each combination of dataset, DUT, and RM using held-out reliability estimated from the training set.
To this end, the training set is randomly partitioned into fitting and held-out subsets in an 8:2 ratio.
For each candidate value, the corresponding reference space and KNN posterior estimator are constructed from the fitting subset, and classification accuracy on the held-out subset serves as the selection criterion.
The parameters are selected in the order in which the geometric adaptations are applied.
First, with WCI omitted, $\omega$ is selected from $\{0.25,0.50,0.75\}$ to maximize classification accuracy on the held-out subset.
Next, the CSA strength defined by the selected $\omega$ is fixed, and $\beta$ is selected from $\{0,0.25,0.50,0.75\}$ to maximize this accuracy, thereby determining the CSA and WCI strengths for that configuration.
The selected values are reused across all subsequent experimental conditions and repetitions without accessing candidate test labels.

\section{Results}
\label{sec_results}

\subsection{RQ1: Prioritization}
To answer RQ1, the prioritization effectiveness of \textsc{ReMaP} is evaluated across 17 combinations of datasets and candidate set conditions.
The comparison covers 24 baseline methods that produce complete prioritization sequences.
Baseline configurations for which implementation support for the corresponding model architecture or data modality was unavailable could not be evaluated.
Beyond these technical constraints, configurations with prohibitively high execution times were not included in the comparison.
Specifically, RTS, CertPri, and PRIMA are incompatible with the DeiT architecture used for ImageNet-100.
They are also unavailable for the point cloud and audio modalities represented by ModelNet40 and ESC-50, respectively.
Moreover, KMNC-CAM requires more than 100~h on SVHN and more than 10~h on ImageNet-100.
Each applicable configuration was repeated five times, and Table~\ref{tab_apfd_new} reports the mean APFD.

\begingroup
\definecolor{apfdnominalband}{HTML}{D8E7F3}
\definecolor{apfdcorruptedband}{HTML}{DCECDC}
\definecolor{apfdadversarialband}{HTML}{F7E0CF}
\definecolor{nominalmark}{HTML}{3979A8}
\definecolor{corruptedmark}{HTML}{3F8552}
\definecolor{adversarialmark}{HTML}{B86732}
\newcommand{\apfdResultCell}[2]{\cellcolor{#1!9}#2}
\begin{table*}[t]
\centering
\caption{APFD Results on Nominal (Nom.), Corrupted (Corr.), and Adversarial (Adv.) Data.}
\label{tab_apfd_new}
\resizebox{\textwidth}{!}{%
\begin{threeparttable}
\begin{tabular}{c l *{7}{c} | *{5}{c} | *{5}{c} | cccc}
\toprule
\multicolumn{2}{c}{Method} & \multicolumn{7}{c|}{\cellcolor{apfdnominalband}\textbf{Nominal}} & \multicolumn{5}{c|}{\cellcolor{apfdcorruptedband}\textbf{Corrupted}} & \multicolumn{5}{c|}{\cellcolor{apfdadversarialband}\textbf{Adversarial}} & \multirow{2}{*}{Avail.} & Stat. & \multicolumn{2}{c}{Avg.} \\
\cmidrule(lr){3-9}\cmidrule(lr){10-14}\cmidrule(lr){15-19}\cmidrule(lr){21-21}\cmidrule(lr){22-23}
Family & Method & MNIST & Fashion & CIFAR-10 & SVHN & IM-100 & MN40 & ESC-50 & MNIST & Fashion & CIFAR-10 & SVHN & IM-100 & MNIST & Fashion & CIFAR-10 & SVHN & IM-100 & & W/T/L & $\Delta$APFD & Rank \\
\midrule
\multirow{4}{*}{\rotatebox{90}{Coverage}} & NAC\mbox{-}CTM & \apfdResultCell{nominalmark}{54.184} & \apfdResultCell{nominalmark}{31.944} & \apfdResultCell{nominalmark}{46.242} & \apfdResultCell{nominalmark}{67.048} & \apfdResultCell{nominalmark}{67.948} & \apfdResultCell{nominalmark}{45.779} & \apfdResultCell{nominalmark}{48.103} & \apfdResultCell{corruptedmark}{47.724} & \apfdResultCell{corruptedmark}{52.213} & \apfdResultCell{corruptedmark}{48.190} & \apfdResultCell{corruptedmark}{69.390} & \apfdResultCell{corruptedmark}{66.700} & \apfdResultCell{adversarialmark}{36.249} & \apfdResultCell{adversarialmark}{63.488} & \apfdResultCell{adversarialmark}{54.893} & \textbf{69.396} & \apfdResultCell{adversarialmark}{67.107} & 17/17 & 16/0/1 & +29.84 & 15.6 \\
 & NAC\mbox{-}CAM & \apfdResultCell{nominalmark}{51.394} & \apfdResultCell{nominalmark}{49.929} & \apfdResultCell{nominalmark}{50.023} & \apfdResultCell{nominalmark}{50.930} & \apfdResultCell{nominalmark}{49.652} & \apfdResultCell{nominalmark}{51.561} & \apfdResultCell{nominalmark}{49.349} & \apfdResultCell{corruptedmark}{48.916} & \apfdResultCell{corruptedmark}{49.853} & \apfdResultCell{corruptedmark}{49.784} & \apfdResultCell{corruptedmark}{50.277} & \apfdResultCell{corruptedmark}{49.967} & \apfdResultCell{adversarialmark}{49.722} & \apfdResultCell{adversarialmark}{49.904} & \apfdResultCell{adversarialmark}{50.096} & \apfdResultCell{adversarialmark}{49.954} & \apfdResultCell{adversarialmark}{49.931} & 17/17 & 17/0/0 & +34.86 & 19.9 \\
 & KMNC\mbox{-}CTM & \apfdResultCell{nominalmark}{60.363} & \apfdResultCell{nominalmark}{50.718} & \apfdResultCell{nominalmark}{49.701} & \apfdResultCell{nominalmark}{49.741} & \apfdResultCell{nominalmark}{52.966} & \apfdResultCell{nominalmark}{50.415} & \apfdResultCell{nominalmark}{50.364} & \apfdResultCell{corruptedmark}{41.435} & \apfdResultCell{corruptedmark}{45.529} & \apfdResultCell{corruptedmark}{47.770} & \apfdResultCell{corruptedmark}{45.694} & \apfdResultCell{corruptedmark}{52.571} & \apfdResultCell{adversarialmark}{24.550} & \apfdResultCell{adversarialmark}{26.697} & \apfdResultCell{adversarialmark}{33.564} & \apfdResultCell{adversarialmark}{27.506} & \apfdResultCell{adversarialmark}{54.079} & 17/17 & 17/0/0 & +40.01 & 21.3 \\
 & KMNC\mbox{-}CAM & \apfdResultCell{nominalmark}{42.803} & \apfdResultCell{nominalmark}{41.030} & \apfdResultCell{nominalmark}{39.700} & -- & -- & \apfdResultCell{nominalmark}{48.127} & \apfdResultCell{nominalmark}{47.832} & \apfdResultCell{corruptedmark}{46.512} & \apfdResultCell{corruptedmark}{46.740} & \apfdResultCell{corruptedmark}{41.264} & -- & -- & \apfdResultCell{adversarialmark}{35.609} & \apfdResultCell{adversarialmark}{54.782} & \apfdResultCell{adversarialmark}{53.445} & -- & -- & 11/17 & 11/0/0 & +39.31 & 21.0 \\
\midrule
\multirow{6}{*}{\rotatebox{90}{Surprise}} & LSA & \apfdResultCell{nominalmark}{58.097} & \apfdResultCell{nominalmark}{52.413} & \apfdResultCell{nominalmark}{49.744} & \apfdResultCell{nominalmark}{49.628} & \apfdResultCell{nominalmark}{55.658} & \apfdResultCell{nominalmark}{51.476} & \apfdResultCell{nominalmark}{47.923} & \apfdResultCell{corruptedmark}{52.001} & \apfdResultCell{corruptedmark}{50.653} & \apfdResultCell{corruptedmark}{49.913} & \apfdResultCell{corruptedmark}{50.179} & \apfdResultCell{corruptedmark}{55.473} & \apfdResultCell{adversarialmark}{49.343} & \apfdResultCell{adversarialmark}{52.620} & \apfdResultCell{adversarialmark}{51.180} & \apfdResultCell{adversarialmark}{49.915} & \apfdResultCell{adversarialmark}{56.320} & 17/17 & 17/0/0 & +33.02 & 17.8 \\
 & PC\mbox{-}LSA & \apfdResultCell{nominalmark}{48.034} & \apfdResultCell{nominalmark}{55.487} & \apfdResultCell{nominalmark}{52.955} & \apfdResultCell{nominalmark}{49.628} & \apfdResultCell{nominalmark}{49.874} & \apfdResultCell{nominalmark}{51.476} & \apfdResultCell{nominalmark}{47.923} & \apfdResultCell{corruptedmark}{49.454} & \apfdResultCell{corruptedmark}{49.975} & \apfdResultCell{corruptedmark}{52.008} & \apfdResultCell{corruptedmark}{50.179} & \apfdResultCell{corruptedmark}{49.930} & \apfdResultCell{adversarialmark}{50.036} & \apfdResultCell{adversarialmark}{50.061} & \apfdResultCell{adversarialmark}{49.992} & \apfdResultCell{adversarialmark}{49.915} & \apfdResultCell{adversarialmark}{49.431} & 17/17 & 17/0/0 & +34.56 & 19.6 \\
 & PC\mbox{-}MLSA & \apfdResultCell{nominalmark}{64.780} & \apfdResultCell{nominalmark}{53.859} & \apfdResultCell{nominalmark}{52.626} & \apfdResultCell{nominalmark}{53.685} & \apfdResultCell{nominalmark}{56.905} & \apfdResultCell{nominalmark}{59.981} & \apfdResultCell{nominalmark}{63.764} & \apfdResultCell{corruptedmark}{53.573} & \apfdResultCell{corruptedmark}{50.455} & \apfdResultCell{corruptedmark}{51.996} & \apfdResultCell{corruptedmark}{52.433} & \apfdResultCell{corruptedmark}{56.222} & \apfdResultCell{adversarialmark}{51.279} & \apfdResultCell{adversarialmark}{52.281} & \apfdResultCell{adversarialmark}{51.828} & \apfdResultCell{adversarialmark}{51.276} & \apfdResultCell{adversarialmark}{55.966} & 17/17 & 17/0/0 & +30.06 & 14.6 \\
 & PC\mbox{-}DSA & \apfdResultCell{nominalmark}{49.359} & \apfdResultCell{nominalmark}{49.327} & \apfdResultCell{nominalmark}{50.266} & \apfdResultCell{nominalmark}{50.334} & \apfdResultCell{nominalmark}{50.184} & \apfdResultCell{nominalmark}{49.489} & \apfdResultCell{nominalmark}{47.329} & \apfdResultCell{corruptedmark}{49.979} & \apfdResultCell{corruptedmark}{49.947} & \apfdResultCell{corruptedmark}{50.013} & \apfdResultCell{corruptedmark}{50.331} & \apfdResultCell{corruptedmark}{50.385} & \apfdResultCell{adversarialmark}{49.933} & \apfdResultCell{adversarialmark}{50.103} & \apfdResultCell{adversarialmark}{50.119} & \apfdResultCell{adversarialmark}{49.941} & \apfdResultCell{adversarialmark}{49.655} & 17/17 & 17/0/0 & +35.13 & 19.9 \\
 & PC\mbox{-}MDSA & \apfdResultCell{nominalmark}{61.440} & \apfdResultCell{nominalmark}{51.383} & \apfdResultCell{nominalmark}{51.461} & \apfdResultCell{nominalmark}{50.723} & \apfdResultCell{nominalmark}{55.645} & \apfdResultCell{nominalmark}{53.517} & \apfdResultCell{nominalmark}{66.412} & \apfdResultCell{corruptedmark}{50.465} & \apfdResultCell{corruptedmark}{50.047} & \apfdResultCell{corruptedmark}{50.690} & \apfdResultCell{corruptedmark}{51.539} & \apfdResultCell{corruptedmark}{55.749} & \apfdResultCell{adversarialmark}{51.870} & \apfdResultCell{adversarialmark}{51.517} & \apfdResultCell{adversarialmark}{51.795} & \apfdResultCell{adversarialmark}{50.640} & \apfdResultCell{adversarialmark}{54.591} & 17/17 & 17/0/0 & +31.44 & 16.1 \\
 & PC\mbox{-}MMDSA & \apfdResultCell{nominalmark}{57.143} & \apfdResultCell{nominalmark}{50.333} & \apfdResultCell{nominalmark}{50.736} & \apfdResultCell{nominalmark}{50.965} & \apfdResultCell{nominalmark}{52.223} & \apfdResultCell{nominalmark}{56.160} & \apfdResultCell{nominalmark}{56.053} & \apfdResultCell{corruptedmark}{50.498} & \apfdResultCell{corruptedmark}{49.873} & \apfdResultCell{corruptedmark}{50.444} & \apfdResultCell{corruptedmark}{50.825} & \apfdResultCell{corruptedmark}{52.568} & \apfdResultCell{adversarialmark}{51.758} & \apfdResultCell{adversarialmark}{51.951} & \apfdResultCell{adversarialmark}{51.644} & \apfdResultCell{adversarialmark}{51.191} & \apfdResultCell{adversarialmark}{50.814} & 17/17 & 17/0/0 & +32.86 & 17.0 \\
\midrule
\multirow{7}{*}{\rotatebox{90}{Uncertainty}} & DeepGini & \apfdResultCell{nominalmark}{97.737} & \apfdResultCell{nominalmark}{83.680} & \apfdResultCell{nominalmark}{77.158} & \apfdResultCell{nominalmark}{88.724} & \apfdResultCell{nominalmark}{86.894} & \apfdResultCell{nominalmark}{81.231} & \apfdResultCell{nominalmark}{82.766} & \apfdResultCell{corruptedmark}{82.697} & \apfdResultCell{corruptedmark}{54.753} & \apfdResultCell{corruptedmark}{70.062} & \apfdResultCell{corruptedmark}{87.760} & \apfdResultCell{corruptedmark}{86.012} & \apfdResultCell{adversarialmark}{62.104} & \apfdResultCell{adversarialmark}{51.635} & \apfdResultCell{adversarialmark}{49.647} & \apfdResultCell{adversarialmark}{50.283} & \apfdResultCell{adversarialmark}{84.342} & 17/17 & 17/0/0 & +9.79 & 8.1 \\
 & MaxP & \apfdResultCell{nominalmark}{97.743} & \apfdResultCell{nominalmark}{83.678} & \apfdResultCell{nominalmark}{77.144} & \apfdResultCell{nominalmark}{88.716} & \apfdResultCell{nominalmark}{86.872} & \apfdResultCell{nominalmark}{81.546} & \apfdResultCell{nominalmark}{83.016} & \apfdResultCell{corruptedmark}{82.871} & \apfdResultCell{corruptedmark}{54.753} & \apfdResultCell{corruptedmark}{70.042} & \apfdResultCell{corruptedmark}{87.755} & \apfdResultCell{corruptedmark}{86.064} & \apfdResultCell{adversarialmark}{62.090} & \apfdResultCell{adversarialmark}{51.633} & \apfdResultCell{adversarialmark}{49.646} & \apfdResultCell{adversarialmark}{50.310} & \apfdResultCell{adversarialmark}{84.373} & 17/17 & 17/0/0 & +9.74 & 8.1 \\
 & Margin & \apfdResultCell{nominalmark}{97.755} & \apfdResultCell{nominalmark}{83.867} & \apfdResultCell{nominalmark}{77.182} & \apfdResultCell{nominalmark}{88.764} & \apfdResultCell{nominalmark}{87.010} & \apfdResultCell{nominalmark}{83.117} & \apfdResultCell{nominalmark}{83.495} & \apfdResultCell{corruptedmark}{83.048} & \apfdResultCell{corruptedmark}{54.748} & \apfdResultCell{corruptedmark}{70.103} & \apfdResultCell{corruptedmark}{87.790} & \apfdResultCell{corruptedmark}{86.344} & \apfdResultCell{adversarialmark}{61.888} & \apfdResultCell{adversarialmark}{51.730} & \apfdResultCell{adversarialmark}{49.768} & \apfdResultCell{adversarialmark}{50.397} & \apfdResultCell{adversarialmark}{84.500} & 17/17 & 17/0/0 & +9.55 & 6.6 \\
 & Entropy & \apfdResultCell{nominalmark}{97.662} & \apfdResultCell{nominalmark}{83.922} & \apfdResultCell{nominalmark}{77.821} & \apfdResultCell{nominalmark}{88.669} & \apfdResultCell{nominalmark}{86.222} & \apfdResultCell{nominalmark}{79.737} & \apfdResultCell{nominalmark}{81.799} & \apfdResultCell{corruptedmark}{82.241} & \apfdResultCell{corruptedmark}{54.754} & \apfdResultCell{corruptedmark}{70.795} & \apfdResultCell{corruptedmark}{87.729} & \apfdResultCell{corruptedmark}{84.956} & \apfdResultCell{adversarialmark}{62.470} & \apfdResultCell{adversarialmark}{52.037} & \apfdResultCell{adversarialmark}{50.796} & \apfdResultCell{adversarialmark}{50.255} & \apfdResultCell{adversarialmark}{83.563} & 17/17 & 17/0/0 & +9.91 & 7.9 \\
 & LOF & \apfdResultCell{nominalmark}{90.745} & \apfdResultCell{nominalmark}{78.672} & \apfdResultCell{nominalmark}{71.080} & \apfdResultCell{nominalmark}{70.485} & \apfdResultCell{nominalmark}{56.455} & \apfdResultCell{nominalmark}{75.723} & \apfdResultCell{nominalmark}{58.473} & \apfdResultCell{corruptedmark}{72.381} & \apfdResultCell{corruptedmark}{54.234} & \apfdResultCell{corruptedmark}{66.021} & \apfdResultCell{corruptedmark}{68.386} & \apfdResultCell{corruptedmark}{55.287} & \apfdResultCell{adversarialmark}{74.225} & \apfdResultCell{adversarialmark}{71.869} & \apfdResultCell{adversarialmark}{59.954} & \apfdResultCell{adversarialmark}{65.050} & \apfdResultCell{adversarialmark}{50.708} & 17/17 & 17/0/0 & +17.89 & 10.7 \\
 & FAST & \apfdResultCell{nominalmark}{96.563} & \apfdResultCell{nominalmark}{81.963} & \apfdResultCell{nominalmark}{76.782} & \apfdResultCell{nominalmark}{86.633} & \apfdResultCell{nominalmark}{80.638} & \apfdResultCell{nominalmark}{79.090} & \apfdResultCell{nominalmark}{82.799} & \apfdResultCell{corruptedmark}{80.951} & \apfdResultCell{corruptedmark}{55.045} & \apfdResultCell{corruptedmark}{70.613} & \apfdResultCell{corruptedmark}{85.606} & \apfdResultCell{corruptedmark}{79.036} & \apfdResultCell{adversarialmark}{64.065} & \apfdResultCell{adversarialmark}{51.541} & \apfdResultCell{adversarialmark}{49.300} & \apfdResultCell{adversarialmark}{49.135} & \apfdResultCell{adversarialmark}{77.294} & 17/17 & 17/0/0 & +11.58 & 10.4 \\
 & NNS & \apfdResultCell{nominalmark}{97.639} & \apfdResultCell{nominalmark}{80.632} & \apfdResultCell{nominalmark}{75.795} & \apfdResultCell{nominalmark}{88.539} & \apfdResultCell{nominalmark}{86.977} & \apfdResultCell{nominalmark}{80.533} & \apfdResultCell{nominalmark}{81.973} & \apfdResultCell{corruptedmark}{82.667} & \apfdResultCell{corruptedmark}{53.877} & \apfdResultCell{corruptedmark}{70.241} & \apfdResultCell{corruptedmark}{87.557} & \apfdResultCell{corruptedmark}{86.248} & \apfdResultCell{adversarialmark}{60.482} & \apfdResultCell{adversarialmark}{58.309} & \apfdResultCell{adversarialmark}{54.417} & \apfdResultCell{adversarialmark}{53.420} & \apfdResultCell{adversarialmark}{84.560} & 17/17 & 17/0/0 & +9.41 & 7.6 \\
\midrule
\multirow{8}{*}{\rotatebox{90}{Mechanism}} & NSS & \apfdResultCell{nominalmark}{46.775} & \apfdResultCell{nominalmark}{57.026} & \apfdResultCell{nominalmark}{53.434} & \apfdResultCell{nominalmark}{54.089} & \apfdResultCell{nominalmark}{67.366} & -- & -- & \apfdResultCell{corruptedmark}{45.836} & \apfdResultCell{corruptedmark}{51.961} & \apfdResultCell{corruptedmark}{53.486} & \apfdResultCell{corruptedmark}{55.290} & \apfdResultCell{corruptedmark}{67.412} & \apfdResultCell{adversarialmark}{47.627} & \apfdResultCell{adversarialmark}{59.214} & \apfdResultCell{adversarialmark}{54.407} & \apfdResultCell{adversarialmark}{56.643} & \apfdResultCell{adversarialmark}{69.057} & 15/17 & 15/0/0 & +28.18 & 14.6 \\
 & ATS & \apfdResultCell{nominalmark}{93.467} & \apfdResultCell{nominalmark}{69.282} & \apfdResultCell{nominalmark}{67.073} & \apfdResultCell{nominalmark}{81.997} & \apfdResultCell{nominalmark}{82.623} & \apfdResultCell{nominalmark}{78.127} & \apfdResultCell{nominalmark}{83.397} & \apfdResultCell{corruptedmark}{80.449} & \apfdResultCell{corruptedmark}{53.583} & \apfdResultCell{corruptedmark}{62.795} & \apfdResultCell{corruptedmark}{81.414} & \apfdResultCell{corruptedmark}{81.133} & \apfdResultCell{adversarialmark}{60.799} & \apfdResultCell{adversarialmark}{56.327} & \apfdResultCell{adversarialmark}{54.176} & \apfdResultCell{adversarialmark}{58.088} & \apfdResultCell{adversarialmark}{79.888} & 17/17 & 17/0/0 & +12.90 & 10.5 \\
 & RTS & \apfdResultCell{nominalmark}{86.419} & \apfdResultCell{nominalmark}{77.565} & \apfdResultCell{nominalmark}{70.658} & \apfdResultCell{nominalmark}{79.881} & -- & -- & -- & \apfdResultCell{corruptedmark}{77.068} & \apfdResultCell{corruptedmark}{58.897} & \apfdResultCell{corruptedmark}{65.144} & \apfdResultCell{corruptedmark}{78.903} & -- & \apfdResultCell{adversarialmark}{65.774} & \apfdResultCell{adversarialmark}{61.088} & \apfdResultCell{adversarialmark}{50.315} & \apfdResultCell{adversarialmark}{45.908} & -- & 12/17 & 12/0/0 & +15.02 & 11.8 \\
 & CertPri & \apfdResultCell{nominalmark}{97.767} & \apfdResultCell{nominalmark}{82.198} & \apfdResultCell{nominalmark}{72.709} & \apfdResultCell{nominalmark}{88.930} & -- & -- & -- & \apfdResultCell{corruptedmark}{83.013} & \apfdResultCell{corruptedmark}{53.238} & \apfdResultCell{corruptedmark}{65.595} & \apfdResultCell{corruptedmark}{87.879} & -- & \apfdResultCell{adversarialmark}{61.765} & \apfdResultCell{adversarialmark}{48.769} & \apfdResultCell{adversarialmark}{48.951} & \apfdResultCell{adversarialmark}{52.219} & -- & 12/17 & 12/0/0 & +12.91 & 10.3 \\
 & PRIMA & \apfdResultCell{nominalmark}{96.597} & \apfdResultCell{nominalmark}{85.415} & \apfdResultCell{nominalmark}{70.038} & \apfdResultCell{nominalmark}{82.483} & -- & -- & -- & \apfdResultCell{corruptedmark}{81.949} & \apfdResultCell{corruptedmark}{54.911} & \apfdResultCell{corruptedmark}{66.356} & \apfdResultCell{corruptedmark}{82.064} & -- & \apfdResultCell{adversarialmark}{61.681} & \apfdResultCell{adversarialmark}{59.479} & \apfdResultCell{adversarialmark}{56.371} & \apfdResultCell{adversarialmark}{58.559} & -- & 12/17 & 12/0/0 & +11.83 & 7.9 \\
 & DATIS$_{\text{r}}$ & \apfdResultCell{nominalmark}{95.064} & \apfdResultCell{nominalmark}{81.452} & \apfdResultCell{nominalmark}{75.743} & \apfdResultCell{nominalmark}{81.832} & \apfdResultCell{nominalmark}{85.932} & \apfdResultCell{nominalmark}{82.771} & \apfdResultCell{nominalmark}{80.190} & \apfdResultCell{corruptedmark}{86.267} & \apfdResultCell{corruptedmark}{53.839} & \apfdResultCell{corruptedmark}{69.980} & \apfdResultCell{corruptedmark}{80.138} & \apfdResultCell{corruptedmark}{85.161} & \apfdResultCell{adversarialmark}{51.802} & \apfdResultCell{adversarialmark}{58.758} & \apfdResultCell{adversarialmark}{54.923} & \apfdResultCell{adversarialmark}{47.669} & \apfdResultCell{adversarialmark}{83.511} & 17/17 & 17/0/0 & +11.11 & 9.6 \\
 & DuFP & \apfdResultCell{nominalmark}{97.515} & \apfdResultCell{nominalmark}{87.468} & \apfdResultCell{nominalmark}{78.830} & \apfdResultCell{nominalmark}{90.870} & \apfdResultCell{nominalmark}{87.368} & \apfdResultCell{nominalmark}{81.793} & \apfdResultCell{nominalmark}{86.462} & \apfdResultCell{corruptedmark}{89.061} & \apfdResultCell{corruptedmark}{55.919} & \apfdResultCell{corruptedmark}{72.466} & \apfdResultCell{corruptedmark}{90.036} & \apfdResultCell{corruptedmark}{86.644} & \apfdResultCell{adversarialmark}{72.358} & \apfdResultCell{adversarialmark}{66.774} & \apfdResultCell{adversarialmark}{55.559} & \apfdResultCell{adversarialmark}{65.841} & \apfdResultCell{adversarialmark}{85.072} & 17/17 & 17/0/0 & +5.52 & 2.8 \\
 & \textbf{\textsc{ReMaP}} & \textbf{98.593} & \textbf{91.640} & \textbf{89.997} & \textbf{91.231} & \textbf{88.510} & \textbf{86.965} & \textbf{94.586} & \textbf{92.226} & \textbf{64.443} & \textbf{84.719} & \textbf{90.313} & \textbf{88.247} & \textbf{79.652} & \textbf{75.172} & \textbf{72.280} & 67.653 & \textbf{87.656} & 17/17 & -- & -- & 1.1 \\
\bottomrule
\end{tabular}
\begin{tablenotes}
\item[1.]
For each setting, the highest APFD is highlighted in \textbf{bold}.
\item[2.]
As shown in Table~\ref{tab_apfd_new}, baseline entries significantly outperformed by \textsc{ReMaP} are marked with light \tightcolorbox{nominalmark!9}{blue\hspace{1pt}}, \tightcolorbox{corruptedmark!9}{green\hspace{1pt}}, or \tightcolorbox{adversarialmark!9}{orange\hspace{1pt}} blocks.
The colors correspond to the nominal, corrupted, and adversarial scenarios, respectively.
\item[3.]
W/T/L denotes the numbers of settings in which \textsc{ReMaP} achieves statistically higher, statistically indistinguishable, or statistically lower APFD than the corresponding baseline, respectively.
\end{tablenotes}
\end{threeparttable}}
\end{table*}
\endgroup

The rightmost columns of Table~\ref{tab_apfd_new} summarize the overall comparison between \textsc{ReMaP} and each baseline.
The \emph{Avail.} column reports the number of settings in which the baseline is applicable.
The $\Delta$APFD column reports the mean APFD difference of \textsc{ReMaP} relative to each baseline across their shared settings, while the \emph{Rank} column reports the mean rank of each method across its available settings.
To account for variation across runs, APFD values from five runs are evaluated in both directions using one-sided Wilcoxon signed-rank tests, and Cliff's $\delta$ is calculated.
Only outcomes satisfying $p < 0.05$ and an absolute Cliff's $\delta$ of at least $0.147$ are classified as wins or losses.
A win indicates that \textsc{ReMaP} significantly outperforms the baseline, whereas a loss indicates that the baseline significantly outperforms \textsc{ReMaP}.
Comparisons that yield neither outcome are counted as ties.
As shown in Table~\ref{tab_apfd_new}, \textsc{ReMaP} achieves the highest APFD in 16 of the 17 settings, indicating that it consistently prioritizes fault-inducing inputs across datasets and candidate set conditions.
\textsc{ReMaP} attains the best average rank of 1.1 across the aggregate metrics.
DuFP follows with an average rank of 2.8.
Although DuFP demonstrates consistently strong performance among the baselines, \textsc{ReMaP} retains a mean APFD advantage of 5.52.
Overall, the results indicate that incorporating an FM as a reference enables \textsc{ReMaP} to achieve more effective prioritization than existing methods.

The performance gains of \textsc{ReMaP} extend across all four baseline families.
Relative to the strongest coverage and surprise baselines, \textsc{ReMaP} achieves relative APFD improvements of 54.2\% and 54.8\%, respectively.
Its APFD also improves by 12.5\% and 7.0\% over the strongest uncertainty and mechanism baselines, respectively.
These results indicate that \textsc{ReMaP} maintains a performance advantage in the overall comparison across baseline families.

Across data scenarios, \textsc{ReMaP} exhibits a consistent prioritization advantage.
It achieves the highest APFD in all seven nominal settings and all five corrupted settings.
It also achieves the best performance in four of the five adversarial settings.
The only exception occurs for SVHN under the adversarial condition, where NAC-CTM attains a marginally higher APFD than \textsc{ReMaP}.
This result may arise because adversarial inputs trigger less prevalent neuron activation patterns that are more readily captured by coverage metrics.
This isolated exception does not alter the trend of \textsc{ReMaP} achieving the best performance in the remaining settings.
Overall, guided by reference information provided by the RM, the proposed approach achieves more effective prioritization than existing methods across datasets, candidate set conditions, and data scenarios.
\subsection{RQ2: Selection}
To answer RQ2, the effectiveness of \textsc{ReMaP} and the baseline methods in test input selection is evaluated under constrained labeling budgets.
The prioritization approaches generate a complete ordering of candidate inputs, whereas selection approaches directly return a subset whose size is determined by the labeling budget.
For prioritization methods, the top-ranked candidate subset of the size prescribed by the labeling budget is taken as the selection result.
Labeling budgets are set to 1\%, 3\%, 5\%, and 10\% of the candidate set, and then increased in 10\% increments to 50\%.
Specifically, SETS is evaluated on SVHN only up to a 40\% labeling budget.
The result under a 50\% labeling budget is omitted because evaluating this setting would incur a prohibitively high time cost with limited practical value.
The selection effectiveness of each result is measured by TRC.

\begin{figure*}[!t]
    \centering
    \includegraphics[width=\textwidth]{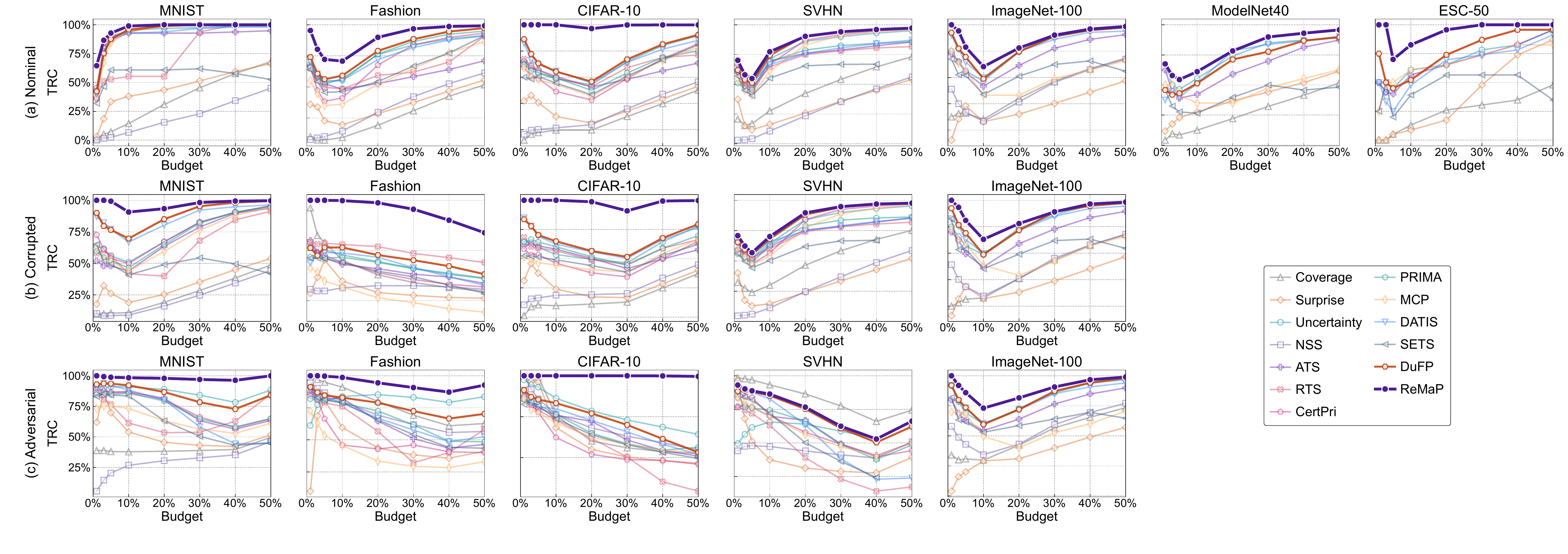}
    \caption{TRC of Test Input Selection under Different Labeling Budgets.}
    \label{fig:selection_trc}
\end{figure*}

Figure~\ref{fig:selection_trc} presents TRC comparisons for test input selection under different labeling budgets on nominal, corrupted, and adversarial candidate sets.
For readability, the coverage-based, surprise-based, and uncertainty-based baselines are each represented by the method with the highest APFD in the corresponding category for each dataset and scenario.
The mechanism-based and selection methods are shown separately, along with \textsc{ReMaP} and \textsc{DuFP}.
The horizontal axis indicates the labeling budget, and the vertical axis reports TRC.
As shown in Fig.~\ref{fig:selection_trc}, \textsc{ReMaP} demonstrates strong overall selection performance.
Across the 136 combinations of datasets, candidate set conditions, and labeling budgets shown in the figure, \textsc{ReMaP} attains the highest TRC in 91.9\% of cases (125/136), with a unique best result in 86.0\% (117/136).
Overall, the results show that our approach maintains a selection advantage under diverse test settings.
The advantage is more clearly reflected at lower labeling budgets.
At budgets from 1\% to 10\%, \textsc{ReMaP} attains the highest TRC in 94.1\% (64/68) of combinations, with a unique best result in 92.6\% (63/68).
Because a higher TRC indicates that the selected subset approaches the highest fault coverage attainable under the same budget, these results show that our approach can retain more fault-inducing inputs under constrained labeling budgets.

Across the nominal and corrupted data scenarios, \textsc{ReMaP} attains the highest TRC in 94.6\% (53/56) and 100.0\% (40/40) of the settings, respectively.
For adversarial candidate sets, the corresponding rate remains 80.0\% (32/40), although one systematic exception exists.
This exception occurs in the adversarial SVHN setting, where the coverage-based representative outperforms \textsc{ReMaP} at every budget point.
This may be because adversarial inputs trigger neuron activation patterns that are uncommon in nominal data and are directly captured by coverage-based methods.
In most of the remaining settings, \textsc{ReMaP} achieves the best performance.
Overall, these results indicate that our approach retains its advantage when applied to test input selection under fixed labeling budgets.
\subsection{RQ3: Efficiency}

The efficiency of \textsc{ReMaP} is evaluated by measuring the time cost of the entire test input prioritization procedure.
For a fair comparison, measurements for all methods begin with the same inputs and end when their ordered outputs are produced.
For \textsc{ReMaP}, this process includes feature extraction from the DUT and RM, uncertainty estimation in both representation spaces, reliability-guided fusion, and final prioritization.

\begin{table}[t]
	\centering
	\caption{Time Cost of Test Input Prioritization}
	\label{tab_efficiency}
		\resizebox{\columnwidth}{!}{ 
			\begin{threeparttable}
				\setlength{\tabcolsep}{2pt}
				\renewcommand{\arraystretch}{1.1}
				{\scriptsize
					\begin{tabular}{c c *{7}{c}}
						\toprule
						\multicolumn{2}{c}{\textbf{Method}} & MNIST & Fashion & CIFAR\mbox{-}10 & SVHN & ImageNet\mbox{-}100 & ModelNet40 & ESC\mbox{-}50 \\
						\midrule

						\multirow{4}{*}{\rotatebox{90}{Coverage}}
						& NAC\mbox{-}CTM   & 3.36\,s & 8.19\,s & 4.42\,s & 1\,m\,3\,s & 24.15\,s & 5.77\,s & 15.19\,s \\
						& NAC\mbox{-}CAM   & 1.79\,s & 7.04\,s & 7.92\,s & 13\,m\,39\,s & 22.38\,s & 6.45\,s & 13.37\,s \\
						& KMNC\mbox{-}CTM  & 2\,m\,9\,s & 11\,m\,47\,s & 12\,m\,9\,s & 3\,h\,49\,m & 5\,m\,55\,s & 7\,m\,8\,s & 3\,m\,4\,s \\
						& KMNC\mbox{-}CAM  & 34\,m\,28\,s & 2\,h\,18\,m & 2\,h\,6\,m & $>$100\,h & $>$10\,h & 23\,m\,42\,s & 3\,m\,36\,s \\
						\midrule

						\multirow{6}{*}{\rotatebox{90}{Surprise}}
						& LSA              & 55.08\,s & 59.61\,s & 52.05\,s & 26\,m\,27\,s & 6\,m\,55\,s & 28.47\,s & 46.58\,s \\
						& PC\mbox{-}LSA    & 9.35\,s & 17.26\,s & 14.65\,s & 3\,m\,47\,s & 5\,m\,42\,s & 21.34\,s & 52.84\,s \\
						& PC\mbox{-}MLSA   & 18.49\,s & 16.10\,s & 13.83\,s & 2\,m\,26\,s & 5\,m\,42\,s & 22.00\,s & 59.07\,s \\
						& PC\mbox{-}DSA    & 4\,m\,30\,s & 23\,m\,23\,s & 17\,m\,39\,s & 9\,h\,52\,m & 7\,m\,40\,s & 2\,m\,45\,s & 56.45\,s \\
						& PC\mbox{-}MDSA   & 7.06\,s & 31.99\,s & 31.94\,s & 25\,m\,49\,s & 5\,m\,27\,s & 52.91\,s & 2\,m\,58\,s \\
						& PC\mbox{-}MMDSA  & 15.20\,s & 46.02\,s & 44.66\,s & 29\,m\,8\,s & 5\,m\,54\,s & 1\,m\,25\,s & 5\,m\,39\,s \\
						\midrule

						\multirow{7}{*}{\rotatebox{90}{Uncertainty}}
						& DeepGini         & 3.21\,s & 0.03\,s & 0.03\,s & 0.06\,s & 0.02\,s & 0.01\,s & 0.01\,s \\
						& MaxP             & 0.01\,s & 0.03\,s & 0.02\,s & 0.06\,s & 0.01\,s & 0.01\,s & 0.01\,s \\
						& Margin           & 0.01\,s & 0.03\,s & 0.03\,s & 0.06\,s & 0.02\,s & 0.01\,s & 0.01\,s \\
						& Entropy          & 0.02\,s & 0.03\,s & 0.03\,s & 0.06\,s & 0.02\,s & 0.01\,s & 0.01\,s \\
						& LOF              & 1\,m\,55\,s & 1\,m\,59\,s & 1\,m\,23\,s & 3\,m\,46\,s & 8\,m\,28\,s & 0.39\,s & 0.07\,s \\
						& FAST             & 58.80\,s & 7.10\,s & 6.83\,s & 15\,m\,24\,s & 46\,m\,55\,s & 11.53\,s & 1\,m\,21\,s \\
						& NNS              & 4.08\,s & 4.63\,s & 4.05\,s & 12.4\,s & 1.03\,s & 0.27\,s & 0.05\,s \\
						\midrule

						\multirow{7}{*}{\rotatebox{90}{Mechanism}}
						& NSS              & 9.05\,s & 4.86\,s & 5.09\,s & 12.4\,s & 1\,m\,54\,s & -- & -- \\
						& ATS              & 2.12\,s & 9.44\,s & 10.50\,s & 1\,m\,29\,s & 43\,m\,3\,s & 5\,m\,33\,s & 22.92\,s \\
						& RTS              & 4\,m\,37\,s & 10\,m\,12\,s & 11\,m\,25\,s & 36\,m\,42\,s & -- & -- & -- \\
						& CertPri          & 5\,m\,56\,s & 15\,m\,6\,s & 15\,m\,37\,s & 53\,m\,3\,s & -- & -- & -- \\

						& PRIMA            & 1\,h\,2\,m & 31\,m\,54\,s & 48\,m\,23\,s & 1\,h\,11\,m & -- & -- & -- \\
						& DATIS$_{\text{r}}$ & 5.63\,s & 4.94\,s & 5.64\,s & 14.21\,s & 4\,m\,57\,s & 16.85\,s & 48.61\,s \\

						& {{DuFP}}    & 11.38\,s & 13.87\,s & 12.40\,s & 38.08\,s & 5\,m\,43\,s & 17.16\,s & 53.10\,s \\
						& \textbf{\textsc{ReMaP}}    & \textbf{6\,m\,52\,s} & \textbf{6\,m\,44\,s} & \textbf{5\,m\,47\,s} & \textbf{10\,m\,8\,s} & \textbf{18\,m\,15\,s} & \textbf{2\,m\,0\,s} & \textbf{1\,m\,18\,s} \\
						\bottomrule
					\end{tabular}
				}
			\end{threeparttable}
		}
\end{table}

Table~\ref{tab_efficiency} presents the time costs of all compared prioritization methods.
The results show substantial variation in the time costs of baseline methods across method categories.
Conventional uncertainty methods such as MaxP, Margin, and Entropy complete within one second in all settings.
This efficiency results from directly computing uncertainty metrics from output probability vectors.
In contrast, methods that require the extraction of internal activation features incur higher time costs.
Among coverage methods, the coarse-grained NAC typically completes within minutes, whereas the fine-grained KMNC requires several hours in high cost settings.
Surprise-based methods show similar variation, as PC\mbox{-}DSA requires 9\,h\,52\,m on SVHN.
Mechanism-based methods likewise display substantial cost variation.
NNS and DATIS$_{\text{r}}$ require only uncertainty calibration and feature neighborhood support computation in the feature space, respectively.
Consequently, both methods complete in seconds or minutes.
By contrast, CertPri individually perturbs each test input, and RTS computes similarities among a large number of sample pairs.
These additional operations raise their time costs to minutes or tens of minutes.
PRIMA generates a large number of mutated inputs and mutated models through mutation testing, resulting in costs exceeding one hour on MNIST and SVHN.

Across all datasets, the time required by \textsc{ReMaP} to complete the full process ranges from 1\,m\,18\,s to 18\,m\,15\,s.
Compared with methods that rely only on DUT information, \textsc{ReMaP} incurs additional computation to obtain RM representations and estimate the corresponding uncertainty.
Most of the resulting overhead stems from the additional forward inference required for RM feature extraction.
The RM features extracted from the training set can be reused across nominal, corrupted, and adversarial evaluation scenarios as well as for practical online prioritization.
Thus, RM inference over the training set is performed only once per configuration, making the additional time cost more acceptable in practical testing.
Nevertheless, \textsc{ReMaP} completes the full process within 20 minutes in every setting.
Although obtaining RM evidence introduces additional time cost, the following ablation study demonstrates that it yields substantial gains in prioritization effectiveness.
Overall, \textsc{ReMaP} balances the computation needed to obtain RM evidence with the improvement in prioritization effectiveness it provides.
\subsection{RQ4: Ablation Study}

\subsubsection{Reference-Guided Uncertainty Fusion}

Test input prioritization based on the DUT's own uncertainty is limited to a single model perspective.
To complement this perspective, \textsc{ReMaP} integrates RM-derived uncertainty with the DUT-derived signal through reliability-guided fusion.
This ablation evaluates the contribution of the reference signal to test input prioritization by comparing the full \textsc{ReMaP} configuration with its DUT-only and RM-only variants.
These two ablation variants were constructed by removing one uncertainty input from the fusion mechanism.
The compared configurations are specified as follows.
\begin{itemize}
\item \textbf{DUT-only:} This variant removes the reference signal from the fusion mechanism.
It relies only on the DUT's self-assessment and thus essentially serves as a conventional prioritization baseline based on uncertainty without FM assistance.
\item \textbf{RM-only:} This variant removes the DUT-derived uncertainty from the fusion mechanism.
It relies solely on RM-derived uncertainty estimated in the adapted RM representation space to assess which test inputs are broadly susceptible to misclassification.
\item \textbf{\textsc{ReMaP}:} \textsc{ReMaP} jointly considers DUT-derived and RM-derived uncertainty signals through reliability-guided fusion.
The RM contribution is weighted according to reference-side classification reliability.
\end{itemize}

\begin{figure*}[!t]
	\centering
	\includegraphics[width=\textwidth]{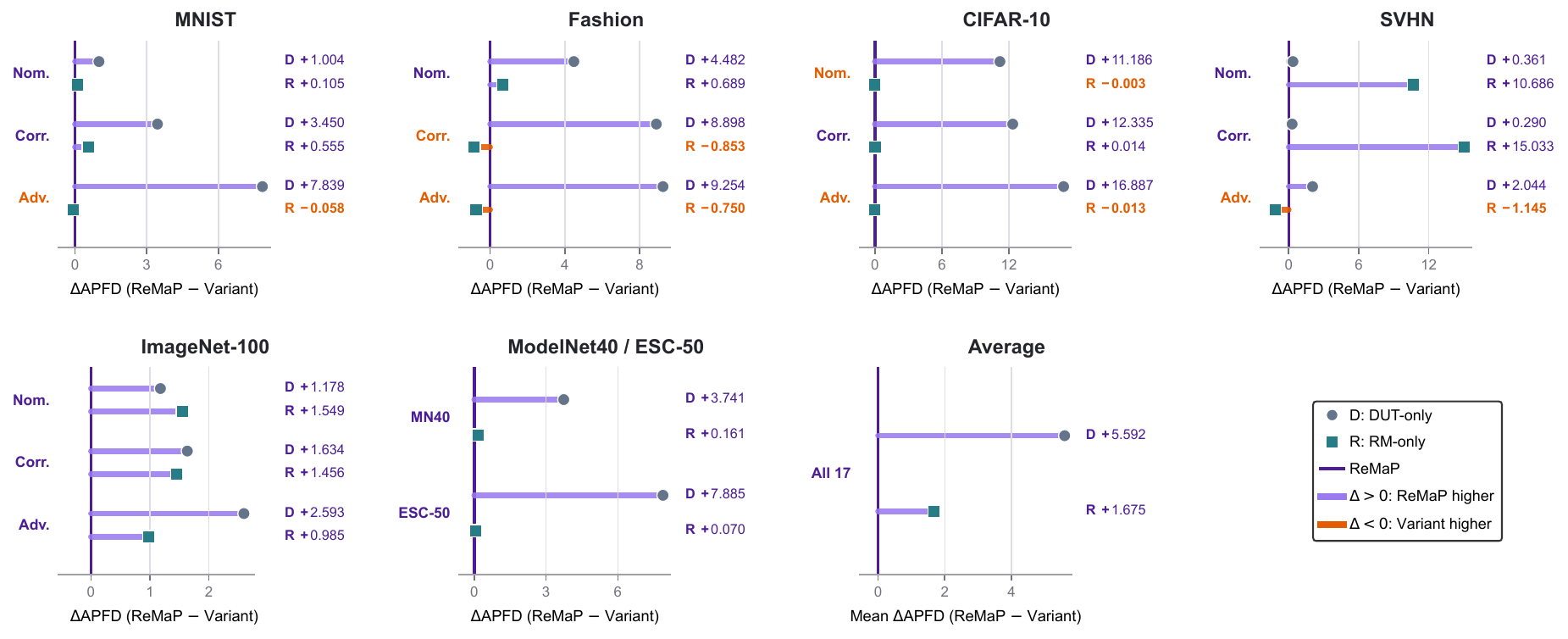}
	\caption{APFD Differences between \textsc{ReMaP} and Its Single-Signal Variants.}
	\label{fig:ablation_fusion}
\end{figure*}

Figure~\ref{fig:ablation_fusion} reports $\Delta$APFD, computed as the APFD of \textsc{ReMaP} minus that of each single-signal variant.
The vertical line at zero represents \textsc{ReMaP}, while comparisons against DUT-only and RM-only are denoted by D and R, respectively.
Purple segments extending to the right of this line indicate an advantage for \textsc{ReMaP}, whereas orange segments extending to the left indicate an advantage for the corresponding variant.
\textsc{ReMaP} outperforms DUT-only in all 17 settings, with an average APFD improvement of 5.592.
This consistent improvement indicates that RM-derived uncertainty provides complementary information beyond the DUT signal.
Compared with RM-only, \textsc{ReMaP} achieves higher APFD in 11 of the 17 settings, with an average APFD improvement of 1.675.
RM-only obtains higher APFD in the remaining six settings, but its largest margin over \textsc{ReMaP} is only 1.145.
On nominal and corrupted SVHN data, \textsc{ReMaP} exceeds RM-only by 10.686 and 15.033, respectively.
These results indicate that RM-derived uncertainty is informative but less consistent when used alone, whereas reliability-guided fusion yields the strongest overall prioritization performance.

\subsubsection{Reference Geometry Adaptation}

To adapt the RM feature space to the DUT's classification task, \textsc{ReMaP} incorporates within-class isotropization and cross-space alignment.
This ablation removes these components individually and jointly to evaluate their separate contributions and joint effect on test input prioritization.

Three variants were derived from the default configuration to distinguish the effects of the two processing components.
Cross-space alignment and within-class isotropization are abbreviated as CSA and WCI, respectively.
The configurations are defined as follows.
\begin{itemize}
\item \textbf{\textsc{ReMaP} (w/o CSA):} This variant sets $\omega=0$, disabling CSA while retaining WCI.
\item \textbf{\textsc{ReMaP} (w/o WCI):} This variant sets $\beta=0$, disabling WCI while retaining CSA.
\item \textbf{\textsc{ReMaP} (w/o Both):} This variant sets $\beta=0$ and $\omega=0$, disabling both CSA and WCI.
\item \textbf{\textsc{ReMaP}:} The default configuration retains both CSA and WCI.
\end{itemize}

\begin{table*}[t]
\centering
\caption{APFD Results of the Reference Geometry Adaptation Ablation.}
\label{tab_ablation_geometry}
\resizebox{\textwidth}{!}{
\setlength{\tabcolsep}{2pt}
\renewcommand{\arraystretch}{1.0}
\begin{tabular}{l *{17}{c} | c}
\toprule
\multirow{2}{*}{Variant} &
\multicolumn{3}{c}{MNIST} & \multicolumn{3}{c}{Fashion} & \multicolumn{3}{c}{CIFAR\mbox{-}10} & \multicolumn{3}{c}{SVHN} & \multicolumn{3}{c}{ImageNet\mbox{-}100} & ModelNet40 & ESC\mbox{-}50 & \multirow{2}{*}{Avg.} \\
\cmidrule(lr){2-4}\cmidrule(lr){5-7}\cmidrule(lr){8-10}\cmidrule(lr){11-13}\cmidrule(lr){14-16}\cmidrule(lr){17-17}\cmidrule(lr){18-18}
& Nom. & Corr. & Adv. & Nom. & Corr. & Adv. & Nom. & Corr. & Adv. & Nom. & Corr. & Adv. & Nom. & Corr. & Adv. & Nom. & Nom. & \\
\midrule
\textsc{ReMaP} (w/o CSA)
& 98.319 & \textbf{92.564} & 79.559 & 91.418 & \textbf{64.643} & 75.002 & 89.974 & 84.608 & 72.261 & 91.139 & 90.178 & 66.909 & 88.290 & 87.960 & 87.645 & 86.782 & 94.582 & 84.814 \\
\textsc{ReMaP} (w/o WCI)
& 98.064 & 90.825 & 79.378 & 91.382 & 63.521 & 75.102 & 89.950 & 84.487 & 72.243 & 91.163 & 90.303 & 67.079 & 88.286 & 87.871 & 86.628 & \textbf{86.965} & 94.181 & 84.555 \\
\textsc{ReMaP} (w/o Both)
& 98.125 & 90.979 & 79.288 & 91.253 & 63.352 & 74.824 & 89.907 & 84.206 & 72.214 & 91.089 & 90.196 & 66.588 & 88.017 & 87.645 & 87.023 & 86.723 & 94.123 & 84.444 \\
\textbf{\textsc{ReMaP}}
& \textbf{98.593} & 92.226 & \textbf{79.652} & \textbf{91.640} & 64.443 & \textbf{75.172} & \textbf{89.997} & \textbf{84.719} & \textbf{72.280} & \textbf{91.231} & \textbf{90.313} & \textbf{67.653} & \textbf{88.510} & \textbf{88.247} & \textbf{87.656} & \textbf{86.965} & \textbf{94.586} & \textbf{84.934} \\
\bottomrule
\end{tabular}
}
\end{table*}

As shown in Table~\ref{tab_ablation_geometry}, \textsc{ReMaP} achieves a mean APFD of 84.934 and attains the highest APFD in 15 of the 17 settings.
Compared with the w/o Both variant, the default configuration achieves higher APFD in every setting, with a mean advantage of 0.490.
When CSA or WCI is removed individually, the mean APFD declines to 84.814 and 84.555, corresponding to reductions of 0.120 and 0.379, respectively.
The larger overall degradation from removing WCI suggests that within-class isotropization provides a stronger overall contribution in the present evaluation.
Although w/o CSA slightly outperforms the default configuration on corrupted MNIST and Fashion data, removing both components yields the largest performance reduction, indicating that the two geometry adaptation components are complementary.

\subsubsection{Choice of Reference Model}
Test input prioritization in \textsc{ReMaP} is informed by RM information, and its performance may therefore depend on the selected RM.
This ablation investigates whether its observed advantage relies on a particular reference model.
Image classification is examined because it remains the most prevalent task modality in ML testing research \cite{ml_testing_survey} and offers diverse pretrained FMs for comparison.
Four pretrained image FMs with distinct sources of supervision and learning objectives are compared.
Two RMs learn from paired images and texts through different alignment objectives.
The remaining RMs learn visual representations through self-supervision and supervised image classification, respectively.
The \textsc{ReMaP} variants are defined as follows.
\begin{itemize}
\item \textbf{\textsc{ReMaP} (DINOv2):} This variant employs DINOv2 ViT-B/14 \cite{dinov2}, which learns visual representations through self-supervision.
\item \textbf{\textsc{ReMaP} (SigLIP):} This variant employs SigLIP ViT-SO400M/14 \cite{siglip}, pretrained to align paired images and texts with a sigmoid objective.
\item \textbf{\textsc{ReMaP} (Supervised ViT):} This variant employs a supervised ViT-L/16 \cite{supervised_vit}, pretrained for image classification with class labels.
\item \textbf{\textsc{ReMaP} (CLIP):} The default variant employs CLIP ViT-L/14 \cite{clip}, pretrained on paired images and texts with a softmax contrastive objective.
\end{itemize}

\begin{table*}[t]
\centering
\caption{APFD Results of \textsc{ReMaP} Variants with Different Reference Models.}
\label{tab_ablation_reference_model}
\resizebox{\textwidth}{!}{
\setlength{\tabcolsep}{2pt}
\renewcommand{\arraystretch}{1.0}
\begin{tabular}{l *{15}{c} | c}
\toprule
\multirow{2}{*}{Variant} &
\multicolumn{3}{c}{MNIST} & \multicolumn{3}{c}{Fashion} & \multicolumn{3}{c}{CIFAR\mbox{-}10} & \multicolumn{3}{c}{SVHN} & \multicolumn{3}{c|}{ImageNet\mbox{-}100} & \multirow{2}{*}{Avg.} \\
\cmidrule(lr){2-4}\cmidrule(lr){5-7}\cmidrule(lr){8-10}\cmidrule(lr){11-13}\cmidrule(lr){14-16}
& Nom. & Corr. & Adv. & Nom. & Corr. & Adv. & Nom. & Corr. & Adv. & Nom. & Corr. & Adv. & Nom. & Corr. & Adv. & \\
\midrule
\textsc{ReMaP} (DINOv2)
& 98.327 & 91.045 & 79.307 & 90.643 & 64.900 & 74.286 & 90.007 & 85.006 & 72.286 & 90.880 & 90.071 & 66.082 & 89.231 & 89.088 & 88.488 & 83.976 \\
\textsc{ReMaP} (SigLIP)
& 97.870 & \textbf{92.590} & \textbf{79.761} & 90.838 & 65.091 & 74.586 & 90.013 & 84.651 & 72.258 & 91.079 & \textbf{90.315} & 67.390 & 89.219 & 89.025 & 88.403 & \textbf{84.206} \\
\textsc{ReMaP} (Sup. ViT)
& 98.166 & 91.711 & 78.959 & 90.930 & \textbf{65.630} & 74.798 & \textbf{90.052} & \textbf{85.230} & \textbf{72.317} & 90.915 & 90.113 & 66.096 & \textbf{89.692} & \textbf{89.375} & \textbf{88.523} & 84.167 \\
\textbf{\textsc{ReMaP} (CLIP)}
& \textbf{98.593} & 92.226 & 79.652 & \textbf{91.640} & 64.443 & \textbf{75.172} & 89.997 & 84.719 & 72.280 & \textbf{91.231} & 90.313 & \textbf{67.653} & 88.510 & 88.247 & 87.656 & 84.155 \\
\midrule
\textit{Max.--Min.}
& 0.723 & 1.545 & 0.802 & 0.997 & 1.187 & 0.886 & 0.055 & 0.579 & 0.059 & 0.351 & 0.244 & 1.571 & 1.182 & 1.128 & 0.867 & 0.230 \\
\bottomrule
\end{tabular}
}
\end{table*}

As shown in Table~\ref{tab_ablation_reference_model}, SigLIP achieves the highest mean APFD of 84.206.
The \textit{Max.--Min.} row reports, for each setting, the difference between the highest and lowest APFD among the four RMs.
These differences range from 0.055 to 1.571, while the maximum difference in mean APFD is only 0.230.
The RM with the highest APFD varies across settings, and no single pretraining paradigm prevails in every setting.
CLIP has been widely used for tasks that connect vision and language.
Its standard softmax contrastive objective aligns visual representations with semantic descriptions in natural language.
This alignment enables CLIP to provide a broader semantic reference for the DUT and motivates its use as the default RM.
The limited performance variation among the four RMs indicates that \textsc{ReMaP} does not depend on a particular FM or its training objective.
FMs with alternative pretraining paradigms yield comparable results, demonstrating the robustness of the proposed approach to RM choice.

\subsubsection{Effect of \texorpdfstring{$p$}{p}}
In \textsc{ReMaP}, the reliability exponent $p$ determines the contribution of RM uncertainty to the fused prioritization score.
In Eq.~\ref{eq_reliability_guided_fusion}, the global classification reliability $r$ of the RM determines weights of $r^p$ and $1-r^p$ for the RM and DUT uncertainty estimates, respectively.
A larger $p$ assigns less weight to RM uncertainty and more to DUT uncertainty, whereas a smaller $p$ has the opposite effect.
We adopt $p=4$ as the fixed setting in the main experiments and examine the sensitivity of prioritization performance to this choice.

In this ablation, $p$ is set to 1, 2, 4, and 8 to compare prioritization performance under different reliability exponents.
The APFD results for these variants are reported in Table~\ref{tab_ablation_p}.

\begin{table*}[t]
\centering
\caption{APFD Results of \textsc{ReMaP} Variants with Different Values of $p$.}
\label{tab_ablation_p}
\resizebox{\textwidth}{!}{
\setlength{\tabcolsep}{2pt}
\renewcommand{\arraystretch}{1.0}
\begin{tabular}{l *{17}{c} | c}
\toprule
\multirow{2}{*}{Variant} &
\multicolumn{3}{c}{MNIST} & \multicolumn{3}{c}{Fashion} & \multicolumn{3}{c}{CIFAR\mbox{-}10} & \multicolumn{3}{c}{SVHN} & \multicolumn{3}{c}{ImageNet\mbox{-}100} & ModelNet40 & ESC\mbox{-}50 & \multirow{2}{*}{Avg.} \\
\cmidrule(lr){2-4}\cmidrule(lr){5-7}\cmidrule(lr){8-10}\cmidrule(lr){11-13}\cmidrule(lr){14-16}\cmidrule(lr){17-17}\cmidrule(lr){18-18}
& Nom. & Corr. & Adv. & Nom. & Corr. & Adv. & Nom. & Corr. & Adv. & Nom. & Corr. & Adv. & Nom. & Corr. & Adv. & Nom. & Nom. & \\
\midrule
\textsc{ReMaP} ($p=1$)
& 98.517 & 91.827 & \textbf{79.698} & 91.407 & \textbf{65.222} & \textbf{75.899} & \textbf{89.999} & 84.712 & \textbf{72.291} & 89.546 & 88.154 & \textbf{70.353} & 87.625 & 87.418 & 87.186 & 87.200 & 94.556 & 84.801 \\
\textsc{ReMaP} ($p=2$)
& 98.542 & 91.972 & 79.684 & 91.624 & 65.042 & 75.727 & \textbf{89.999} & 84.717 & 72.289 & 91.045 & 89.989 & 69.449 & 88.050 & 87.830 & 87.476 & \textbf{87.269} & 94.573 & \textbf{85.016} \\
\textbf{\textsc{ReMaP} ($p=4$)}
& 98.593 & 92.226 & 79.652 & \textbf{91.640} & 64.443 & 75.172 & 89.997 & \textbf{84.719} & 72.280 & \textbf{91.231} & \textbf{90.313} & 67.653 & 88.510 & 88.247 & \textbf{87.656} & 86.965 & \textbf{94.586} & 84.934 \\
\textsc{ReMaP} ($p=8$)
& \textbf{98.675} & \textbf{92.599} & 79.571 & 91.011 & 62.720 & 73.558 & 89.985 & 84.689 & 72.249 & 90.974 & 90.115 & 66.092 & \textbf{88.680} & \textbf{88.332} & 87.382 & 86.006 & 94.569 & 84.542 \\
\bottomrule
\end{tabular}
}
\end{table*}

As shown in Table~\ref{tab_ablation_p}, mean APFD rises slightly from $p=1$ to $p=2$ and then declines as $p$ increases further.
Across the four variants, mean APFD ranges from 84.542 to 85.016, corresponding to a maximum difference of 0.474.
The fixed setting $p=4$ achieves a mean APFD of 84.934, only 0.082 below the highest value obtained at $p=2$.
The best-performing value of $p$ varies across settings, indicating that increasing $p$ does not consistently improve prioritization performance.
Overall, mean performance remains relatively stable across the examined values despite variation among individual settings.
These results support $p=4$ as a reasonable fixed setting without setting-specific tuning.

\section{Discussion}
\label{sec_discussion}

\subsection{Comparison with Similar Work}

\begin{CJK}{UTF8}{gbsn}
Prior to \textsc{ReMaP}, several studies explored the use of knowledge encoded in foundation models as external reference information to facilitate model failure identification \cite{decider,fdtest,great_md_alike}.
DECIDER \cite{decider} employs a large language model to generate class-specific semantic attributes, from which a Prior Induced Model is trained.
Model failures are then identified through predictive disagreement between this model and the original classifier.
A related study \cite{great_md_alike} compares local neighbor rankings induced by a DNN and a reference model around the same input, using their structural agreement to calibrate the DNN's predictive confidence.
Furthermore, FDTest \cite{fdtest} targets object detection and uses a pretrained reference to verify existing detections and identify potentially missed objects.
Test images are then prioritized according to the estimated numbers of false positives and false negatives.
These studies and \textsc{ReMaP} share a common objective of using a reference perspective beyond the target model to aid the identification of potential failures.
\end{CJK}

Unlike prior approaches that directly treat external model decisions or cross-model relations as failure criteria, \textsc{ReMaP} adapts general FM representations into a reference geometry for the target classification task.
This geometry is not directly inherited from the representation space formed during pretraining.
Instead, it is adapted to the class structure of the target task, enabling the reference space to characterize task-relevant uncertainty for the same prediction.
Rather than serving as an independent failure criterion, reference uncertainty is integrated with the self-assessment uncertainty of the DUT to calibrate test input priorities.
At the fusion stage, reference uncertainty is weighted according to the classification reliability of the reference model on the current dataset.
Through this design, \textsc{ReMaP} transforms general FM priors into calibration information adapted to the target task and governed by reference reliability, rather than merely adding an external failure detector.

\subsection{Threats to Validity}

Threats to internal validity arise primarily from the correctness of the implementations of \textsc{ReMaP} and the comparison baselines.
For \textsc{ReMaP}, such threats may arise during processing stages such as feature extraction and KNN density estimation.
To mitigate potential bias caused by different implementations of comparable procedures, we followed a unified implementation protocol wherever possible.
For example, feature representations for both the DUT and RM in \textsc{ReMaP} and for methods such as DATIS and \textsc{DuFP} that rely on feature representations were extracted through the same processing pipeline.
For the baselines, official implementations were used whenever available, whereas methods without publicly released code were reimplemented following their original publications.
The resulting implementations were checked against their methodological descriptions to ensure faithfulness to the respective algorithms.
Moreover, each method's hyperparameters were configured as closely as possible to the settings recommended in prior studies, and all methods were evaluated on the same candidate sets under an identical computational environment and evaluation procedure.
Each experimental configuration was repeated five times.
Overall, these measures reduce interference from implementation and configuration choices and provide a basis for a fair comparison between \textsc{ReMaP} and the baselines.
Threats to external validity concern whether the evaluated task types, data modalities, DNN architectures, and candidate set conditions adequately represent the intended application scope of \textsc{ReMaP}.
To mitigate this threat, \textsc{ReMaP} is evaluated on image, point cloud, and audio classification tasks using six representative DNN architectures, examining its performance across different data modalities and model families.
For image classification, \textsc{ReMaP} is also evaluated on nominal, corrupted, and adversarial candidate sets, thereby covering both nominal and distribution shift conditions.
In addition, \textsc{ReMaP} is compared with 26 representative methods from different methodological categories, avoiding conclusions that rely on a limited set of individual baselines.
Nevertheless, the current evidence is limited to classification tasks, and point cloud and audio tasks are evaluated only under nominal conditions.

\subsection{Limitations and Future Work}

Experimental results demonstrate that \textsc{ReMaP} effectively exploits information provided by the RM to improve test input prioritization.
Nevertheless, this design entails corresponding limitations in effectiveness, efficiency, and scalability.
In terms of effectiveness, \textsc{ReMaP} depends on the reliability of the prior knowledge encoded by the FM and the quality of its representations.
If the FM is insufficiently aligned with the target data or task, its signal may provide only limited complementary evidence for prioritization.
Future work could investigate methods to quantify the alignment between an RM and the target task and candidate data, thereby facilitating the selection of a more suitable reference model.
In terms of efficiency, the primary additional computation arises from RM feature extraction and KNN density estimation in high-dimensional feature spaces.
Future work could derive RM signals from a representative subset of the training data to substantially reduce the associated computational cost.
In terms of scalability, the evaluation encompasses image, point cloud, and audio classification.
However, the current evidence remains limited to classification tasks, and point cloud and audio are evaluated only under nominal conditions.
Future work could extend \textsc{ReMaP} to additional modalities and task formulations while establishing appropriate test scenarios under distribution shifts.

\section{Related Work}
\label{sec_relatedwork}

\subsection{DNN Test Prioritization}

DNN test prioritization is a key component of DNN testing, aiming to prioritize the manual labeling and execution of fault-inducing inputs. Existing techniques can be categorized into four types based on their underlying strategies.

\textbf{Coverage-Based Methods}. 
Inspired by traditional software testing, a series of coverage metrics have been proposed to quantify the extent to which test inputs activate the internal states of neural networks. 
Among these, neuron-level metrics such as NAC \cite{deepxplore}, NBC, SNAC, and KMNC \cite{deepgauge}, as well as the layer-level TKNC \cite{deepgauge} metric, have been widely used to guide test prioritization. 
However, the effectiveness of these metrics has been questioned in several studies \cite{dong2019there, harel2020neuron, yan2020correlations, pavlitskaya2022neuron}. 
It has been shown that high coverage is not necessarily correlated with fault detection \cite{harel2020neuron, li2019structural}.

\textbf{Surprise-Based Methods}. 
Built on the intuition that inputs surprising to a DNN model are more likely to trigger faults, Surprise Adequacy (SA) was proposed to quantify how much a test input deviates from the training distribution \cite{sa_icse}. 
Representative methods include the classic LSA, DSA, and MDSA \cite{sa_tosem}, along with their enhanced per-class variants PC-LSA, PC-DSA, and PC-MDSA \cite{simple_tip}, which have been applied to guide test prioritization.

\textbf{Uncertainty-Based Methods}. 
Uncertainty metrics quantify a model's prediction confidence. 
Early approaches adopt simple forms derived directly from the probability vector, such as MaxP \cite{maxp}, Margin \cite{margin}, Entropy \cite{deepgini}, and DeepGini \cite{deepgini}. 
However, several studies have indicated that the prediction confidence of DNNs can be unreliable \cite{calibration}. 
To calibrate prediction probabilities, various methods have been proposed, including NNS \cite{nns} that considers neighboring data, and FAST \cite{fast} that prunes noisy feature dimensions.
Beyond calibration, density-based scores have been borrowed from outlier detection, with LOF \cite{lof} scoring an input by the local density around it relative to that of its neighbors. 
Nevertheless, these approaches estimate uncertainty from model outputs, feature representations, or local neighborhoods without directly examining the mechanisms underlying misclassifications.

\textbf{Failure Mechanism-Based Methods}.
Recent techniques have been developed to investigate failure mechanisms and evaluate the defect-revealing capability of test inputs. 
Representative approaches have been proposed, including ATS \cite{ats} that considers predicted failure patterns, PRIMA \cite{prima} based on mutation testing, CertPri \cite{certpri} targeting adversarial robustness, RTS \cite{rts} that filters out noisy samples, NSS \cite{nss} that accounts for neuron sensitivity, and TDPR \cite{tdpr} that incorporates training dynamics.
Moreover, \textsc{DuFP} \cite{dufp} is our prior work on test input prioritization.
It models local feature neighborhoods through class-conditional density estimation and combines decision ambiguity with distributional atypicality to prioritize fault-inducing inputs.

Test input selection is a closely related task that returns a subset of candidate inputs under a given labeling budget.
Representative methods for test input selection include MCP \cite{mcp}, DATIS \cite{datis}, and SETS \cite{sets}.
MCP \cite{mcp} clusters candidates around decision boundaries, DATIS \cite{datis} ranks them with distance-aware scores before removing redundancy, and SETS \cite{sets} jointly optimizes uncertainty and diversity to maximize the distinct faults covered by the selected subset.
By contrast, for prioritization methods that generate a complete ordering, an equivalent selection result is obtained by retaining the top-ranked inputs within the labeling budget.
The complete ordering therefore makes prioritization methods applicable to both task settings.

Despite the diversity of signals considered by existing techniques, their prioritization decisions remain based on the DUT and its associated data.
As the DUT is itself the object of testing, its learned representation patterns often introduce blind spots into self-assessment.
To address this limitation, \textsc{ReMaP} incorporates an FM as an independent reference to calibrate DUT self-assessment.

\subsection{Active Learning}

Active learning (AL) is a learning paradigm designed to iteratively select informative samples for labeling and subsequent training. It aims to maximize model performance with a limited labeling cost \cite{al_survey}. 
Existing AL approaches are commonly categorized into uncertainty-based and diversity-based strategies. 
The former involves labeling the most uncertain samples, such as BALD \cite{bald} and DBAL \cite{dbal}, which are based on Bayesian theory. 
However, this strategy is sensitive to uncertainty estimation and may lead to the selection of homogeneous samples. 
In contrast, diversity-based sampling aims to cover the overall data distribution, thereby promoting training diversity. 
Representative methods include Core-Set \cite{core_set}, which considers sample coverage, and BADGE \cite{badge}, which incorporates gradient directions.

By comparison, while AL approaches focus on selecting informative samples for training a new model from scratch, prioritization techniques aim to expose fault-inducing inputs in already well-trained models.

\subsection{Misclassification Detection}

Misclassification detection is a framework for evaluating classifier decision outcomes, aimed at determining their trustworthiness \cite{rel_u}. 
It typically relies on confidence thresholds to distinguish between correct and incorrect predictions. 
Traditional approaches use uncertainty metrics to estimate prediction confidence. 
However, recent studies have found that classifiers often overestimate the confidence of misclassified predictions \cite{md_survey}. 
Temperature scaling has emerged as a simple yet effective technique for confidence calibration \cite{calibration}. 
Nevertheless, calibration strategies have been found to be potentially detrimental to failure prediction \cite{rethingking_calibration}. 
In addition, several methods aim to improve uncertainty estimation. 
For example, Rel-U integrates both aleatoric and epistemic uncertainties to refine the classical Rao uncertainty at the class granularity level \cite{rel_u}, thereby providing more reliable estimations.

By comparison, while misclassification detection methods are binary classification tasks that focus on deterministically distinguishing between correct and incorrect predictions, prioritization techniques are ranking tasks aimed at placing fault-inducing samples at the forefront.

\section{Conclusion}
\label{sec_conclusion}
Existing test input prioritization methods predominantly rely on the DUT.
This confines their judgments to a single model perspective and leaves blind spots in the DUT's self-assessment uncorrected.
To address this limitation, we propose \textsc{ReMaP}, which introduces a pretrained FM as an independent reference signal and leverages its broad prior knowledge to provide complementary information for test input prioritization.
\textsc{ReMaP} adapts the RM feature geometry to the target task and estimates uncertainty for each prediction in both the DUT and RM representation spaces.
The reference estimate is then incorporated into DUT uncertainty in accordance with the RM's classification reliability to produce the final prioritization score.
Test inputs are ultimately prioritized according to the resulting score.
Experiments on seven datasets spanning image, point cloud, and audio modalities demonstrate that \textsc{ReMaP} outperforms existing methods overall in both test input prioritization and selection.
It thereby overcomes the single model perspective limitation inherent in existing methods.
Moreover, its performance remains stable across the FMs considered.
Overall, \textsc{ReMaP} provides an effective approach for incorporating FMs as reliable references into DNN test input prioritization.

\bibliographystyle{IEEEtran}
\bibliography{reference}

\begin{thebibliography}{10}
\providecommand{\url}[1]{#1}
\csname url@samestyle\endcsname
\providecommand{\newblock}{\relax}
\providecommand{\bibinfo}[2]{#2}
\providecommand{\BIBentrySTDinterwordspacing}{\spaceskip=0pt\relax}
\providecommand{\BIBentryALTinterwordstretchfactor}{4}
\providecommand{\BIBentryALTinterwordspacing}{\spaceskip=\fontdimen2\font plus
\BIBentryALTinterwordstretchfactor\fontdimen3\font minus
  \fontdimen4\font\relax}
\providecommand{\BIBforeignlanguage}[2]{{%
\expandafter\ifx\csname l@#1\endcsname\relax
\typeout{** WARNING: IEEEtran.bst: No hyphenation pattern has been}%
\typeout{** loaded for the language `#1'. Using the pattern for}%
\typeout{** the default language instead.}%
\else
\language=\csname l@#1\endcsname
\fi
#2}}
\providecommand{\BIBdecl}{\relax}
\BIBdecl

\bibitem{facenet}
F.~Schroff, D.~Kalenichenko, and J.~Philbin, ``Facenet: A unified embedding for
  face recognition and clustering,'' in \emph{2015 IEEE Conference on Computer
  Vision and Pattern Recognition (CVPR)}, 2015, pp. 815--823.

\bibitem{deepspeech2}
\BIBentryALTinterwordspacing
D.~Amodei, S.~Ananthanarayanan, R.~Anubhai, J.~Bai, E.~Battenberg, C.~Case,
  J.~Casper, B.~Catanzaro, Q.~Cheng, G.~Chen, J.~Chen, J.~Chen, Z.~Chen,
  M.~Chrzanowski, A.~Coates, G.~Diamos, K.~Ding, N.~Du, E.~Elsen, J.~Engel,
  W.~Fang, L.~Fan, C.~Fougner, L.~Gao, C.~Gong, A.~Hannun, T.~Han, L.~Johannes,
  B.~Jiang, C.~Ju, B.~Jun, P.~LeGresley, L.~Lin, J.~Liu, Y.~Liu, W.~Li, X.~Li,
  D.~Ma, S.~Narang, A.~Ng, S.~Ozair, Y.~Peng, R.~Prenger, S.~Qian, Z.~Quan,
  J.~Raiman, V.~Rao, S.~Satheesh, D.~Seetapun, S.~Sengupta, K.~Srinet,
  A.~Sriram, H.~Tang, L.~Tang, C.~Wang, J.~Wang, K.~Wang, Y.~Wang, Z.~Wang,
  Z.~Wang, S.~Wu, L.~Wei, B.~Xiao, W.~Xie, Y.~Xie, D.~Yogatama, B.~Yuan,
  J.~Zhan, and Z.~Zhu, ``Deep speech 2 : End-to-end speech recognition in
  english and mandarin,'' in \emph{Proceedings of The 33rd International
  Conference on Machine Learning}, ser. Proceedings of Machine Learning
  Research, M.~F. Balcan and K.~Q. Weinberger, Eds., vol.~48.\hskip 1em plus
  0.5em minus 0.4em\relax New York, New York, USA: PMLR, 20--22 Jun 2016, pp.
  173--182. [Online]. Available:
  \url{https://proceedings.mlr.press/v48/amodei16.html}
\BIBentrySTDinterwordspacing

\bibitem{machine_translation}
D.~Bahdanau, K.~Cho, and Y.~Bengio, ``Neural {Machine} {Translation} by
  {Jointly} {Learning} to {Align} and {Translate},'' in \emph{3rd
  {International} {Conference} on {Learning} {Representations}, {ICLR} 2015,
  {San} {Diego}, {CA}, {USA}, {May} 7-9, 2015, {Conference} {Track}
  {Proceedings}}, Y.~Bengio and Y.~LeCun, Eds., 2015.

\bibitem{deepxplore}
\BIBentryALTinterwordspacing
K.~Pei, Y.~Cao, J.~Yang, and S.~Jana, ``Deepxplore: Automated whitebox testing
  of deep learning systems,'' in \emph{Proceedings of the 26th Symposium on
  Operating Systems Principles}, ser. SOSP '17.\hskip 1em plus 0.5em minus
  0.4em\relax New York, NY, USA: Association for Computing Machinery, 2017, pp.
  1--18. [Online]. Available: \url{https://doi.org/10.1145/3132747.3132785}
\BIBentrySTDinterwordspacing

\bibitem{deepgauge}
\BIBentryALTinterwordspacing
L.~Ma, F.~Juefei-Xu, F.~Zhang, J.~Sun, M.~Xue, B.~Li, C.~Chen, T.~Su, L.~Li,
  Y.~Liu, J.~Zhao, and Y.~Wang, ``Deepgauge: multi-granularity testing criteria
  for deep learning systems,'' in \emph{Proceedings of the 33rd ACM/IEEE
  International Conference on Automated Software Engineering}, ser. ASE
  '18.\hskip 1em plus 0.5em minus 0.4em\relax New York, NY, USA: Association
  for Computing Machinery, 2018, pp. 120--131. [Online]. Available:
  \url{https://doi.org/10.1145/3238147.3238202}
\BIBentrySTDinterwordspacing

\bibitem{ml_testing_survey}
J.~M. Zhang, M.~Harman, L.~Ma, and Y.~Liu, ``Machine learning testing: Survey,
  landscapes and horizons,'' \emph{IEEE Transactions on Software Engineering},
  vol.~48, no.~1, pp. 1--36, 2022.

\bibitem{wong1997study}
W.~Wong, J.~Horgan, S.~London, and H.~Agrawal, ``A study of effective
  regression testing in practice,'' in \emph{Proceedings The Eighth
  International Symposium on Software Reliability Engineering}, 1997, pp.
  264--274.

\bibitem{apfd}
G.~Rothermel, R.~Untch, C.~Chu, and M.~Harrold, ``Prioritizing test cases for
  regression testing,'' \emph{IEEE Transactions on Software Engineering},
  vol.~27, no.~10, pp. 929--948, 2001.

\bibitem{sa_icse}
J.~Kim, R.~Feldt, and S.~Yoo, ``Guiding deep learning system testing using
  surprise adequacy,'' in \emph{2019 IEEE/ACM 41st International Conference on
  Software Engineering (ICSE)}, 2019, pp. 1039--1049.

\bibitem{simple_tip}
\BIBentryALTinterwordspacing
M.~Weiss and P.~Tonella, ``Simple techniques work surprisingly well for neural
  network test prioritization and active learning (replicability study),'' in
  \emph{Proceedings of the 31st ACM SIGSOFT International Symposium on Software
  Testing and Analysis}, ser. ISSTA 2022.\hskip 1em plus 0.5em minus
  0.4em\relax New York, NY, USA: Association for Computing Machinery, 2022, pp.
  139--150. [Online]. Available: \url{https://doi.org/10.1145/3533767.3534375}
\BIBentrySTDinterwordspacing

\bibitem{maxp}
\BIBentryALTinterwordspacing
D.~Hendrycks and K.~Gimpel, ``A baseline for detecting misclassified and
  out-of-distribution examples in neural networks,'' in \emph{International
  Conference on Learning Representations}, 2017. [Online]. Available:
  \url{https://openreview.net/forum?id=Hkg4TI9xl}
\BIBentrySTDinterwordspacing

\bibitem{margin}
T.~Scheffer, C.~Decomain, and S.~Wrobel, ``Active {Hidden} {Markov} {Models}
  for {Information} {Extraction},'' in \emph{Advances in {Intelligent} {Data}
  {Analysis}}, F.~Hoffmann, D.~J. Hand, N.~Adams, D.~Fisher, and G.~Guimaraes,
  Eds.\hskip 1em plus 0.5em minus 0.4em\relax Berlin, Heidelberg: Springer
  Berlin Heidelberg, 2001, pp. 309--318.

\bibitem{deepgini}
\BIBentryALTinterwordspacing
Y.~Feng, Q.~Shi, X.~Gao, J.~Wan, C.~Fang, and Z.~Chen, ``Deepgini: prioritizing
  massive tests to enhance the robustness of deep neural networks,'' in
  \emph{Proceedings of the 29th ACM SIGSOFT International Symposium on Software
  Testing and Analysis}, ser. ISSTA 2020.\hskip 1em plus 0.5em minus
  0.4em\relax New York, NY, USA: Association for Computing Machinery, 2020, pp.
  177--188. [Online]. Available: \url{https://doi.org/10.1145/3395363.3397357}
\BIBentrySTDinterwordspacing

\bibitem{nns}
\BIBentryALTinterwordspacing
S.~Bao, C.~Sha, B.~Chen, X.~Peng, and W.~Zhao, ``In defense of simple
  techniques for neural network test case selection,'' in \emph{Proceedings of
  the 32nd ACM SIGSOFT International Symposium on Software Testing and
  Analysis}, ser. ISSTA 2023.\hskip 1em plus 0.5em minus 0.4em\relax New York,
  NY, USA: Association for Computing Machinery, 2023, pp. 501--513. [Online].
  Available: \url{https://doi.org/10.1145/3597926.3598073}
\BIBentrySTDinterwordspacing

\bibitem{datis}
\BIBentryALTinterwordspacing
Z.~Li, Z.~Xu, R.~Ji, M.~Pan, T.~Zhang, L.~Wang, and X.~Li, ``Distance-aware
  test input selection for deep neural networks,'' in \emph{Proceedings of the
  33rd ACM SIGSOFT International Symposium on Software Testing and Analysis},
  ser. ISSTA 2024.\hskip 1em plus 0.5em minus 0.4em\relax New York, NY, USA:
  Association for Computing Machinery, 2024, pp. 248--260. [Online]. Available:
  \url{https://doi.org/10.1145/3650212.3652125}
\BIBentrySTDinterwordspacing

\bibitem{bommasani2022FoundationModels}
\BIBentryALTinterwordspacing
R.~Bommasani, D.~A. Hudson, E.~Adeli, R.~Altman, S.~Arora, S.~von Arx, M.~S.
  Bernstein, J.~Bohg, A.~Bosselut, E.~Brunskill, E.~Brynjolfsson, S.~Buch,
  D.~Card, R.~Castellon, N.~Chatterji, A.~Chen, K.~Creel, J.~Q. Davis,
  D.~Demszky, C.~Donahue, M.~Doumbouya, E.~Durmus, S.~Ermon, J.~Etchemendy,
  K.~Ethayarajh, L.~Fei-Fei, C.~Finn, T.~Gale, L.~Gillespie, K.~Goel,
  N.~Goodman, S.~Grossman, N.~Guha, T.~Hashimoto, P.~Henderson, J.~Hewitt,
  D.~E. Ho, J.~Hong, K.~Hsu, J.~Huang, T.~Icard, S.~Jain, D.~Jurafsky,
  P.~Kalluri, S.~Karamcheti, G.~Keeling, F.~Khani, O.~Khattab, P.~W. Koh,
  M.~Krass, R.~Krishna, R.~Kuditipudi, A.~Kumar, F.~Ladhak, M.~Lee, T.~Lee,
  J.~Leskovec, I.~Levent, X.~L. Li, X.~Li, T.~Ma, A.~Malik, C.~D. Manning,
  S.~Mirchandani, E.~Mitchell, Z.~Munyikwa, S.~Nair, A.~Narayan, D.~Narayanan,
  B.~Newman, A.~Nie, J.~C. Niebles, H.~Nilforoshan, J.~Nyarko, G.~Ogut, L.~Orr,
  I.~Papadimitriou, J.~S. Park, C.~Piech, E.~Portelance, C.~Potts,
  A.~Raghunathan, R.~Reich, H.~Ren, F.~Rong, Y.~Roohani, C.~Ruiz, J.~Ryan,
  C.~Ré, D.~Sadigh, S.~Sagawa, K.~Santhanam, A.~Shih, K.~Srinivasan,
  A.~Tamkin, R.~Taori, A.~W. Thomas, F.~Tramèr, R.~E. Wang, W.~Wang, B.~Wu,
  J.~Wu, Y.~Wu, S.~M. Xie, M.~Yasunaga, J.~You, M.~Zaharia, M.~Zhang, T.~Zhang,
  X.~Zhang, Y.~Zhang, L.~Zheng, K.~Zhou, and P.~Liang, ``On the opportunities
  and risks of foundation models,'' 2022. [Online]. Available:
  \url{https://arxiv.org/abs/2108.07258}
\BIBentrySTDinterwordspacing

\bibitem{lenet}
Y.~LeCun, L.~Bottou, Y.~Bengio, and P.~Haffner, ``Gradient-based learning
  applied to document recognition,'' \emph{Proceedings of the IEEE}, vol.~86,
  no.~11, pp. 2278--2324, 2002.

\bibitem{deit}
H.~Touvron, M.~Cord, M.~Douze, F.~Massa, A.~Sablayrolles, and H.~J{\'e}gou,
  ``Training data-efficient image transformers \& distillation through
  attention,'' in \emph{International conference on machine learning}.\hskip
  1em plus 0.5em minus 0.4em\relax PMLR, 2021, pp. 10\,347--10\,357.

\bibitem{ast}
\BIBentryALTinterwordspacing
Y.~Gong, Y.-A. Chung, and J.~Glass, ``Ast: Audio spectrogram transformer,''
  2021. [Online]. Available: \url{https://arxiv.org/abs/2104.01778}
\BIBentrySTDinterwordspacing

\bibitem{remap_github}
\BIBentryALTinterwordspacing
H.~Li, ``{ReMaP}: Source code and related resources,'' 2026. [Online].
  Available: \url{https://github.com/Ryan-LHR/ReMaP}
\BIBentrySTDinterwordspacing

\bibitem{decider}
R.~Subramanyam, K.~Thopalli, V.~Narayanaswamy, and J.~J. Thiagarajan,
  ``{DECIDER}: {Leveraging} {Foundation} {Model} {Priors} for {Improved}
  {Model} {Failure} {Detection} and {Explanation},'' in \emph{Computer {Vision}
  – {ECCV} 2024}, A.~Leonardis, E.~Ricci, S.~Roth, O.~Russakovsky,
  T.~Sattler, and G.~Varol, Eds.\hskip 1em plus 0.5em minus 0.4em\relax Cham:
  Springer Nature Switzerland, 2025, pp. 465--482.

\bibitem{great_md_alike}
\BIBentryALTinterwordspacing
A.~Deng, M.~Xiong, and B.~Hooi, ``Great models think alike: Improving model
  reliability via inter-model latent agreement,'' in \emph{Proceedings of the
  40th International Conference on Machine Learning}, ser. Proceedings of
  Machine Learning Research, A.~Krause, E.~Brunskill, K.~Cho, B.~Engelhardt,
  S.~Sabato, and J.~Scarlett, Eds., vol. 202.\hskip 1em plus 0.5em minus
  0.4em\relax PMLR, 23--29 Jul 2023, pp. 7675--7693. [Online]. Available:
  \url{https://proceedings.mlr.press/v202/deng23f.html}
\BIBentrySTDinterwordspacing

\bibitem{dufp}
\BIBentryALTinterwordspacing
H.~Li, S.~Wang, B.~Liu, J.~Chen, W.~Zhu, Y.~Liu, T.~Shi, and S.~Guo, ``When
  ambiguity meets atypicality: Dual-perspective test input prioritization for
  {DNNs},'' in \emph{Proceedings of the 41st IEEE/ACM International Conference
  on Automated Software Engineering}, ser. ASE '26.\hskip 1em plus 0.5em minus
  0.4em\relax New York, NY, USA: Association for Computing Machinery, 2026, pp.
  260--272. [Online]. Available: \url{https://doi.org/10.1145/3832783.3834351}
\BIBentrySTDinterwordspacing

\bibitem{frosst2019analyzing}
N.~Frosst, N.~Papernot, and G.~Hinton, ``Analyzing and improving
  representations with the soft nearest neighbor loss,'' in \emph{International
  conference on machine learning}.\hskip 1em plus 0.5em minus 0.4em\relax PMLR,
  2019, pp. 2012--2020.

\bibitem{trust_score}
H.~Jiang, B.~Kim, M.~Guan, and M.~Gupta, ``To trust or not to trust a
  classifier,'' \emph{Advances in neural information processing systems},
  vol.~31, 2018.

\bibitem{ridge_regression}
\BIBentryALTinterwordspacing
A.~E. Hoerl and R.~W. Kennard, ``Ridge regression: Biased estimation for
  nonorthogonal problems,'' \emph{Technometrics}, vol.~12, no.~1, pp. 55--67,
  1970. [Online]. Available:
  \url{https://doi.org/10.1080/00401706.1970.10488634}
\BIBentrySTDinterwordspacing

\bibitem{coral}
B.~Sun, J.~Feng, and K.~Saenko, ``Return of frustratingly easy domain
  adaptation,'' in \emph{Proceedings of the AAAI conference on artificial
  intelligence}, vol.~30, no.~1, 2016.

\bibitem{rca}
\BIBentryALTinterwordspacing
A.~Bar-Hillel, T.~Hertz, N.~Shental, and D.~Weinshall, ``Learning a
  {Mahalanobis} {Metric} from {Equivalence} {Constraints},'' \emph{Journal of
  Machine Learning Research}, vol.~6, no.~32, pp. 937--965, 2005. [Online].
  Available: \url{http://jmlr.org/papers/v6/bar-hillel05a.html}
\BIBentrySTDinterwordspacing

\bibitem{ledoit2004well}
O.~Ledoit and M.~Wolf, ``A well-conditioned estimator for large-dimensional
  covariance matrices,'' \emph{Journal of multivariate analysis}, vol.~88,
  no.~2, pp. 365--411, 2004.

\bibitem{mnist}
L.~Deng, ``The mnist database of handwritten digit images for machine learning
  research [best of the web],'' \emph{IEEE signal processing magazine},
  vol.~29, no.~6, pp. 141--142, 2012.

\bibitem{fashionmnist}
\BIBentryALTinterwordspacing
H.~Xiao, K.~Rasul, and R.~Vollgraf, ``Fashion-mnist: a novel image dataset for
  benchmarking machine learning algorithms,'' 2017. [Online]. Available:
  \url{https://arxiv.org/abs/1708.07747}
\BIBentrySTDinterwordspacing

\bibitem{cifar10}
A.~Krizhevsky, ``Learning multiple layers of features from tiny images,''
  University of Toronto, Technical Report, 2009.

\bibitem{svhn}
Y.~Netzer, T.~Wang, A.~Coates, A.~Bissacco, B.~Wu, and A.~Y. Ng, ``Reading
  digits in natural images with unsupervised feature learning,'' in \emph{NIPS
  workshop on deep learning and unsupervised feature learning}, 2011.

\bibitem{imagenet100_kaggle}
\BIBentryALTinterwordspacing
A.~Shekhar, ``Imagenet100,'' 2021. [Online]. Available:
  \url{https://www.kaggle.com/datasets/ambityga/imagenet100/data}
\BIBentrySTDinterwordspacing

\bibitem{imagenet}
\BIBentryALTinterwordspacing
O.~Russakovsky, J.~Deng, H.~Su, J.~Krause, S.~Satheesh, S.~Ma, Z.~Huang,
  A.~Karpathy, A.~Khosla, M.~Bernstein, A.~C. Berg, and L.~Fei-Fei,
  ``{ImageNet} {Large} {Scale} {Visual} {Recognition} {Challenge},''
  \emph{International Journal of Computer Vision}, vol. 115, no.~3, pp.
  211--252, Dec. 2015. [Online]. Available:
  \url{https://doi.org/10.1007/s11263-015-0816-y}
\BIBentrySTDinterwordspacing

\bibitem{smir}
\BIBentryALTinterwordspacing
H.~Li, S.~Wang, B.~Liu, T.~Shi, W.~Wu, and Y.~Liu, ``Smir: Minimizing side
  effects in repairing specific misclassifications for deep neural networks,''
  \emph{ACM Trans. Softw. Eng. Methodol.}, vol.~35, no.~7, Jul. 2026. [Online].
  Available: \url{https://doi.org/10.1145/3771545}
\BIBentrySTDinterwordspacing

\bibitem{laidlaw2020perceptual}
\BIBentryALTinterwordspacing
C.~Laidlaw, S.~Singla, and S.~Feizi, ``Perceptual adversarial robustness:
  Defense against unseen threat models,'' in \emph{International Conference on
  Learning Representations}, 2021. [Online]. Available:
  \url{https://openreview.net/forum?id=dFwBosAcJkN}
\BIBentrySTDinterwordspacing

\bibitem{jain_2024_cvpr}
S.~Jain and T.~Dutta, ``Towards understanding and improving adversarial
  robustness of vision transformers,'' in \emph{2024 IEEE/CVF Conference on
  Computer Vision and Pattern Recognition (CVPR)}, 2024, pp. 24\,736--24\,745.

\bibitem{resnet}
K.~He, X.~Zhang, S.~Ren, and J.~Sun, ``Deep residual learning for image
  recognition,'' in \emph{2016 IEEE Conference on Computer Vision and Pattern
  Recognition (CVPR)}, 2016, pp. 770--778.

\bibitem{vgg}
K.~Simonyan and A.~Zisserman, ``Very {Deep} {Convolutional} {Networks} for
  {Large}-{Scale} {Image} {Recognition},'' in \emph{3rd {International}
  {Conference} on {Learning} {Representations}, {ICLR} 2015, {San} {Diego},
  {CA}, {USA}, {May} 7-9, 2015, {Conference} {Track} {Proceedings}}, Y.~Bengio
  and Y.~LeCun, Eds., 2015.

\bibitem{ats}
\BIBentryALTinterwordspacing
X.~Gao, Y.~Feng, Y.~Yin, Z.~Liu, Z.~Chen, and B.~Xu, ``Adaptive test selection
  for deep neural networks,'' in \emph{Proceedings of the 44th International
  Conference on Software Engineering}, ser. ICSE '22.\hskip 1em plus 0.5em
  minus 0.4em\relax New York, NY, USA: Association for Computing Machinery,
  2022, pp. 73--85. [Online]. Available:
  \url{https://doi.org/10.1145/3510003.3510232}
\BIBentrySTDinterwordspacing

\bibitem{rts}
W.~Sun, M.~Yan, Z.~Liu, and D.~Lo, ``Robust test selection for deep neural
  networks,'' \emph{IEEE Transactions on Software Engineering}, vol.~49,
  no.~12, pp. 5250--5278, 2023.

\bibitem{nss}
\BIBentryALTinterwordspacing
D.~Huang, Q.~Bu, Y.~Fu, Y.~Qing, X.~Xie, J.~Chen, and H.~Cui, ``Neuron
  sensitivity-guided test case selection,'' \emph{ACM Trans. Softw. Eng.
  Methodol.}, vol.~33, no.~7, Sep. 2024. [Online]. Available:
  \url{https://doi.org/10.1145/3672454}
\BIBentrySTDinterwordspacing

\bibitem{deit_hf}
\BIBentryALTinterwordspacing
facebook, ``deit-base-patch16-224,'' 2022. [Online]. Available:
  \url{https://huggingface.co/facebook/deit-base-patch16-224}
\BIBentrySTDinterwordspacing

\bibitem{modelnet40}
Z.~Wu, S.~Song, A.~Khosla, F.~Yu, L.~Zhang, X.~Tang, and J.~Xiao, ``3d
  shapenets: A deep representation for volumetric shapes,'' in
  \emph{Proceedings of the IEEE Conference on Computer Vision and Pattern
  Recognition (CVPR)}, June 2015.

\bibitem{dgcnn}
\BIBentryALTinterwordspacing
Y.~Wang, Y.~Sun, Z.~Liu, S.~E. Sarma, M.~M. Bronstein, and J.~M. Solomon,
  ``Dynamic graph cnn for learning on point clouds,'' \emph{ACM Trans. Graph.},
  vol.~38, no.~5, Oct. 2019. [Online]. Available:
  \url{https://doi.org/10.1145/3326362}
\BIBentrySTDinterwordspacing

\bibitem{dgcnn_pytorch}
\BIBentryALTinterwordspacing
A.~Tao, ``{DGCNN.pytorch},'' 2020. [Online]. Available:
  \url{https://github.com/antao97/dgcnn.pytorch}
\BIBentrySTDinterwordspacing

\bibitem{esc50}
\BIBentryALTinterwordspacing
K.~J. Piczak, ``Esc: Dataset for environmental sound classification,'' in
  \emph{Proceedings of the 23rd ACM International Conference on Multimedia},
  ser. MM '15.\hskip 1em plus 0.5em minus 0.4em\relax New York, NY, USA:
  Association for Computing Machinery, 2015, pp. 1015--1018. [Online].
  Available: \url{https://doi.org/10.1145/2733373.2806390}
\BIBentrySTDinterwordspacing

\bibitem{ast_esc50_hf}
\BIBentryALTinterwordspacing
A.~Gassem, ``{ast-esc50-finetuned-fold1},'' 2026. [Online]. Available:
  \url{https://huggingface.co/Adam-ousse/ast-esc50-finetuned-fold1}
\BIBentrySTDinterwordspacing

\bibitem{clip}
\BIBentryALTinterwordspacing
A.~Radford, J.~W. Kim, C.~Hallacy, A.~Ramesh, G.~Goh, S.~Agarwal, G.~Sastry,
  A.~Askell, P.~Mishkin, J.~Clark, G.~Krueger, and I.~Sutskever, ``Learning
  transferable visual models from natural language supervision,'' in
  \emph{Proceedings of the 38th International Conference on Machine Learning},
  ser. Proceedings of Machine Learning Research, M.~Meila and T.~Zhang, Eds.,
  vol. 139.\hskip 1em plus 0.5em minus 0.4em\relax PMLR, 18--24 Jul 2021, pp.
  8748--8763. [Online]. Available:
  \url{https://proceedings.mlr.press/v139/radford21a.html}
\BIBentrySTDinterwordspacing

\bibitem{uni3d}
\BIBentryALTinterwordspacing
J.~Zhou, J.~Wang, B.~Ma, Y.-S. Liu, T.~Huang, and X.~Wang, ``{Uni3D}:
  {Exploring} {Unified} {3D} {Representation} at {Scale},'' in
  \emph{International {Conference} on {Learning} {Representations}}, 2024.
  [Online]. Available:
  \url{https://proceedings.iclr.cc/paper_files/paper/2024/file/cc2c03ce028a1d6cbed6f98cede7f5a9-Paper-Conference.pdf}
\BIBentrySTDinterwordspacing

\bibitem{clap}
B.~Elizalde, S.~Deshmukh, M.~A. Ismail, and H.~Wang, ``Clap learning audio
  concepts from natural language supervision,'' in \emph{ICASSP 2023 - 2023
  IEEE International Conference on Acoustics, Speech and Signal Processing
  (ICASSP)}, 2023, pp. 1--5.

\bibitem{tdpr}
\BIBentryALTinterwordspacing
J.~Shen, Z.~Li, M.~Pan, and X.~Li, ``Prioritizing test inputs for dnns using
  training dynamics,'' in \emph{Proceedings of the 39th IEEE/ACM International
  Conference on Automated Software Engineering}, ser. ASE '24.\hskip 1em plus
  0.5em minus 0.4em\relax New York, NY, USA: Association for Computing
  Machinery, 2024, pp. 1219--1231. [Online]. Available:
  \url{https://doi.org/10.1145/3691620.3695498}
\BIBentrySTDinterwordspacing

\bibitem{certpri}
H.~Zheng, J.~Chen, and H.~Jin, ``Certpri: Certifiable prioritization for deep
  neural networks via movement cost in feature space,'' in \emph{2023 38th
  IEEE/ACM International Conference on Automated Software Engineering (ASE)},
  2023, pp. 1--13.

\bibitem{imagenet_c}
\BIBentryALTinterwordspacing
D.~Hendrycks and T.~Dietterich, ``Benchmarking neural network robustness to
  common corruptions and perturbations,'' in \emph{International Conference on
  Learning Representations}, 2019. [Online]. Available:
  \url{https://openreview.net/forum?id=HJz6tiCqYm}
\BIBentrySTDinterwordspacing

\bibitem{prima}
Z.~Wang, H.~You, J.~Chen, Y.~Zhang, X.~Dong, and W.~Zhang, ``Prioritizing test
  inputs for deep neural networks via mutation analysis,'' in \emph{2021
  IEEE/ACM 43rd International Conference on Software Engineering (ICSE)}, 2021,
  pp. 397--409.

\bibitem{fgsm}
I.~J. Goodfellow, J.~Shlens, and C.~Szegedy, ``Explaining and {Harnessing}
  {Adversarial} {Examples},'' in \emph{3rd {International} {Conference} on
  {Learning} {Representations}, {ICLR} 2015, {San} {Diego}, {CA}, {USA}, {May}
  7-9, 2015, {Conference} {Track} {Proceedings}}, Y.~Bengio and Y.~LeCun, Eds.,
  2015.

\bibitem{bim}
A.~Kurakin, I.~J. Goodfellow, and S.~Bengio, ``Adversarial examples in the
  physical world,'' in \emph{Artificial intelligence safety and
  security}.\hskip 1em plus 0.5em minus 0.4em\relax Chapman and Hall/CRC, 2018,
  pp. 99--112.

\bibitem{pgd}
A.~Madry, A.~Makelov, L.~Schmidt, D.~Tsipras, and A.~Vladu, ``Towards deep
  learning models resistant to adversarial attacks,'' in \emph{International
  Conference on Learning Representations}, 2018.

\bibitem{cw}
N.~Carlini and D.~Wagner, ``Towards evaluating the robustness of neural
  networks,'' in \emph{2017 IEEE Symposium on Security and Privacy (SP)}, 2017,
  pp. 39--57.

\bibitem{deepfool}
S.-M. Moosavi-Dezfooli, A.~Fawzi, and P.~Frossard, ``Deepfool: A simple and
  accurate method to fool deep neural networks,'' in \emph{2016 IEEE Conference
  on Computer Vision and Pattern Recognition (CVPR)}, 2016, pp. 2574--2582.

\bibitem{torchattacks}
\BIBentryALTinterwordspacing
H.~Kim, ``Torchattacks: A pytorch repository for adversarial attacks,'' 2021.
  [Online]. Available: \url{https://arxiv.org/abs/2010.01950}
\BIBentrySTDinterwordspacing

\bibitem{sa_tosem}
\BIBentryALTinterwordspacing
J.~Kim, R.~Feldt, and S.~Yoo, ``Evaluating surprise adequacy for deep learning
  system testing,'' \emph{ACM Trans. Softw. Eng. Methodol.}, vol.~32, no.~2,
  Mar. 2023. [Online]. Available: \url{https://doi.org/10.1145/3546947}
\BIBentrySTDinterwordspacing

\bibitem{lof}
\BIBentryALTinterwordspacing
M.~M. Breunig, H.-P. Kriegel, R.~T. Ng, and J.~Sander, ``Lof: identifying
  density-based local outliers,'' \emph{SIGMOD Rec.}, vol.~29, no.~2, pp.
  93--104, May 2000. [Online]. Available:
  \url{https://doi.org/10.1145/335191.335388}
\BIBentrySTDinterwordspacing

\bibitem{fast}
\BIBentryALTinterwordspacing
J.~Chen, J.~Wang, X.~Zhang, Y.~Sun, M.~Kwiatkowska, J.~Chen, and P.~Cheng,
  ``Fast: Boosting uncertainty-based test prioritization methods for neural
  networks via feature selection,'' in \emph{Proceedings of the 39th IEEE/ACM
  International Conference on Automated Software Engineering}, ser. ASE
  '24.\hskip 1em plus 0.5em minus 0.4em\relax New York, NY, USA: Association
  for Computing Machinery, 2024, pp. 895--906. [Online]. Available:
  \url{https://doi.org/10.1145/3691620.3695472}
\BIBentrySTDinterwordspacing

\bibitem{mcp}
\BIBentryALTinterwordspacing
W.~Shen, Y.~Li, L.~Chen, Y.~Han, Y.~Zhou, and B.~Xu, ``Multiple-boundary
  clustering and prioritization to promote neural network retraining,'' in
  \emph{Proceedings of the 35th IEEE/ACM International Conference on Automated
  Software Engineering}, ser. ASE '20.\hskip 1em plus 0.5em minus 0.4em\relax
  New York, NY, USA: Association for Computing Machinery, 2021, pp. 410--422.
  [Online]. Available: \url{https://doi.org/10.1145/3324884.3416621}
\BIBentrySTDinterwordspacing

\bibitem{sets}
\BIBentryALTinterwordspacing
J.~Wang, H.~Wu, P.~Wang, X.~Niu, and C.~Nie, ``Sets: A simple yet effective dnn
  test selection approach,'' \emph{ACM Trans. Softw. Eng. Methodol.}, vol.~35,
  no.~7, Jul. 2026. [Online]. Available: \url{https://doi.org/10.1145/3772084}
\BIBentrySTDinterwordspacing

\bibitem{ces}
\BIBentryALTinterwordspacing
Z.~Li, X.~Ma, C.~Xu, C.~Cao, J.~Xu, and J.~L\"{u}, ``Boosting operational dnn
  testing efficiency through conditioning,'' in \emph{Proceedings of the 2019
  27th ACM Joint Meeting on European Software Engineering Conference and
  Symposium on the Foundations of Software Engineering}, ser. ESEC/FSE
  2019.\hskip 1em plus 0.5em minus 0.4em\relax New York, NY, USA: Association
  for Computing Machinery, 2019, pp. 499--509. [Online]. Available:
  \url{https://doi.org/10.1145/3338906.3338930}
\BIBentrySTDinterwordspacing

\bibitem{testrank}
Y.~Li, M.~Li, Q.~Lai, Y.~Liu, and Q.~Xu, ``Testrank: Bringing order into
  unlabeled test instances for deep learning tasks,'' \emph{Advances in Neural
  Information Processing Systems}, vol.~34, pp. 20\,874--20\,886, 2021.

\bibitem{dinov2}
\BIBentryALTinterwordspacing
M.~Oquab, T.~Darcet, T.~Moutakanni, H.~V. Vo, M.~Szafraniec, V.~Khalidov,
  P.~Fernandez, D.~HAZIZA, F.~Massa, A.~El-Nouby, M.~Assran, N.~Ballas,
  W.~Galuba, R.~Howes, P.-Y. Huang, S.-W. Li, I.~Misra, M.~Rabbat, V.~Sharma,
  G.~Synnaeve, H.~Xu, H.~Jegou, J.~Mairal, P.~Labatut, A.~Joulin, and
  P.~Bojanowski, ``{DINO}v2: Learning robust visual features without
  supervision,'' \emph{Transactions on Machine Learning Research}, 2024,
  featured Certification. [Online]. Available:
  \url{https://openreview.net/forum?id=a68SUt6zFt}
\BIBentrySTDinterwordspacing

\bibitem{siglip}
X.~Zhai, B.~Mustafa, A.~Kolesnikov, and L.~Beyer, ``Sigmoid loss for language
  image pre-training,'' in \emph{Proceedings of the IEEE/CVF International
  Conference on Computer Vision (ICCV)}, October 2023, pp. 11\,975--11\,986.

\bibitem{supervised_vit}
\BIBentryALTinterwordspacing
A.~Dosovitskiy, L.~Beyer, A.~Kolesnikov, D.~Weissenborn, X.~Zhai,
  T.~Unterthiner, M.~Dehghani, M.~Minderer, G.~Heigold, S.~Gelly, J.~Uszkoreit,
  and N.~Houlsby, ``An image is worth 16x16 words: Transformers for image
  recognition at scale,'' in \emph{International Conference on Learning
  Representations}, 2021. [Online]. Available:
  \url{https://openreview.net/forum?id=YicbFdNTTy}
\BIBentrySTDinterwordspacing

\bibitem{fdtest}
C.~Zhang, Q.~Lai, and Y.~Li, ``Fdtest: Prioritizing test inputs for object
  detection models via foundation model exploitation,'' in \emph{2025
  International Joint Conference on Neural Networks (IJCNN)}, 2025, pp. 1--8.

\bibitem{dong2019there}
Y.~Dong, P.~Zhang, J.~Wang, S.~Liu, J.~Sun, J.~Hao, X.~Wang, L.~Wang, J.~S.
  Dong, and D.~Ting, ``There is limited correlation between coverage and
  robustness for deep neural networks,'' \emph{arXiv preprint
  arXiv:1911.05904}, 2019.

\bibitem{harel2020neuron}
\BIBentryALTinterwordspacing
F.~Harel-Canada, L.~Wang, M.~A. Gulzar, Q.~Gu, and M.~Kim, ``Is neuron coverage
  a meaningful measure for testing deep neural networks?'' in \emph{Proceedings
  of the 28th ACM Joint Meeting on European Software Engineering Conference and
  Symposium on the Foundations of Software Engineering}, ser. ESEC/FSE
  2020.\hskip 1em plus 0.5em minus 0.4em\relax New York, NY, USA: Association
  for Computing Machinery, 2020, pp. 851--862. [Online]. Available:
  \url{https://doi.org/10.1145/3368089.3409754}
\BIBentrySTDinterwordspacing

\bibitem{yan2020correlations}
S.~Yan, G.~Tao, X.~Liu, J.~Zhai, S.~Ma, L.~Xu, and X.~Zhang, ``Correlations
  between deep neural network model coverage criteria and model quality,'' in
  \emph{Proceedings of the 28th ACM Joint Meeting on European Software
  Engineering Conference and Symposium on the Foundations of Software
  Engineering}, 2020, pp. 775--787.

\bibitem{pavlitskaya2022neuron}
S.~Pavlitskaya, {\c{S}}.~Y{\i}km{\i}{\c{s}}, and J.~M. Z{\"o}llner, ``Is neuron
  coverage needed to make person detection more robust?'' in \emph{Proceedings
  of the IEEE/CVF Conference on Computer Vision and Pattern Recognition}, 2022,
  pp. 2889--2897.

\bibitem{li2019structural}
Z.~Li, X.~Ma, C.~Xu, and C.~Cao, ``Structural coverage criteria for neural
  networks could be misleading,'' in \emph{2019 IEEE/ACM 41st International
  Conference on Software Engineering: New Ideas and Emerging Results
  (ICSE-NIER)}, 2019, pp. 89--92.

\bibitem{calibration}
C.~Guo, G.~Pleiss, Y.~Sun, and K.~Q. Weinberger, ``On calibration of modern
  neural networks,'' in \emph{International conference on machine
  learning}.\hskip 1em plus 0.5em minus 0.4em\relax PMLR, 2017, pp. 1321--1330.

\bibitem{al_survey}
B.~Settles, ``Active learning literature survey,'' University of
  Wisconsin--Madison, Computer Sciences Technical Report 1648, 2009.

\bibitem{bald}
N.~Houlsby, F.~Husz{\'a}r, Z.~Ghahramani, and M.~Lengyel, ``Bayesian active
  learning for classification and preference learning,'' \emph{arXiv preprint
  arXiv:1112.5745}, 2011.

\bibitem{dbal}
Y.~Gal, R.~Islam, and Z.~Ghahramani, ``Deep bayesian active learning with image
  data,'' in \emph{International conference on machine learning}.\hskip 1em
  plus 0.5em minus 0.4em\relax PMLR, 2017, pp. 1183--1192.

\bibitem{core_set}
O.~Sener and S.~Savarese, ``Active learning for convolutional neural networks:
  A core-set approach,'' \emph{arXiv preprint arXiv:1708.00489}, 2017.

\bibitem{badge}
J.~T. Ash, C.~Zhang, A.~Krishnamurthy, J.~Langford, and A.~Agarwal, ``Deep
  batch active learning by diverse, uncertain gradient lower bounds,''
  \emph{arXiv preprint arXiv:1906.03671}, 2019.

\bibitem{rel_u}
E.~D.~C. Gomes, M.~Romanelli, G.~Pichler, and P.~Piantanida, ``A data-driven
  measure of relative uncertainty for misclassification detection,'' in
  \emph{The Twelfth International Conference on Learning Representations},
  2023.

\bibitem{md_survey}
X.-Y. Zhang, G.-S. Xie, X.~Li, T.~Mei, and C.-L. Liu, ``A survey on learning to
  reject,'' \emph{Proceedings of the IEEE}, vol. 111, no.~2, pp. 185--215,
  2023.

\bibitem{rethingking_calibration}
F.~Zhu, Z.~Cheng, X.-Y. Zhang, and C.-L. Liu, ``Rethinking confidence
  calibration for failure prediction,'' in \emph{European conference on
  computer vision}.\hskip 1em plus 0.5em minus 0.4em\relax Springer, 2022, pp.
  518--536.

\end{thebibliography}

\end{document}